\documentclass[]{jfm_arxiv}

\makeatletter
\renewenvironment{figure}[1][tbp]
  {\@float{figure}[#1]\fstyle@figure}
  {\end@float}
\makeatother

\usepackage{graphicx}
\usepackage{newtxtext}
\usepackage{comment}
\usepackage{newtxmath}
\usepackage{natbib}
\usepackage{setspace}
\usepackage{subcaption}
\usepackage{hyperref}
\usepackage{tikz}
\usepackage{amsmath}
\usepackage{amssymb}
\usepackage{multirow}
\usepackage{multicol}
\usepackage[mathscr]{eucal}
\usepackage{bm}
\usepackage{eqlist} 
\usepackage{graphicx}
\usepackage{float}
\usepackage{xfrac}
\usepackage{subcaption}
\hypersetup{
    colorlinks = true,
    urlcolor   = blue,
    citecolor  = blue,
}

\newcommand{\RomanNumeralCaps}[1]
\linenumbers
\usepackage{float}
\usepackage{placeins}

\usepackage{algorithm}
\usepackage{algorithmic}
\usepackage{makecell}
\usepackage{booktabs}
\title{Competing Mechanisms of Aerodynamic Drag Generation in Unsteady Compressible Flows}

\author{Sagar Srivastava\aff{1}
  , \and Chitrarth Prasad \aff{1} \corresp{\email{c.prasad@okstate.edu}}}
\affiliation{\aff{1} School of Mechanical and Aerospace Engineering, Oklahoma State University, OK 74078}

\begin{document}

\maketitle

\begin{abstract}
The mechanisms governing unsteady pressure drag in compressible flows are investigated using the Force Partitioning Method (FPM).
A numerical framework for implementing FPM within a general-purpose commercial flow solver is presented, exploiting the mathematical equivalence between the auxiliary-potential equation and steady heat conduction.
Three configurations spanning a wide range of Mach numbers are considered. 
For a low-subsonic airfoil at Mach~0.4, intermittent pressure-drag excursions associated with trailing-edge vortex dynamics comprise both vorticity-induced and local-acceleration contributions.
The latter exhibits a pronounced response during vortex shedding, drawing parallels with the interplay between circulatory and non-circulatory forces in classical unsteady aerodynamics, but in the context of drag generation.
For the airfoil at Mach~0.65, the time-averaged density-gradient contribution becomes comparable to that arising from vorticity, while their instantaneous fluctuations exhibit a predominantly competing relationship.
Spatial partitioning and co-spectral analysis relate this competition to vortex shedding from the separated shear layer and the accompanying compression and expansion waves.
A similar competition is observed in a geometrically and dynamically distinct supersonic retropropulsion configuration at Mach~4.6, where the large positive density-gradient-induced drag is partially cancelled by the negative vorticity-induced contribution.
The competing fluctuations are associated with the coupled dynamics of vortical structures within the recirculation region and bow-shock displacement.
The similarities between the shock-containing flows suggest that competition between vortical and wave-related mechanisms is a more
general feature of unsteady force generation in compressible separated flows.
Although demonstrated here for compressible flows, the FPM formulation and its numerical implementation remain valid in the incompressible limit.
\end{abstract}


\section{Introduction} \label{sec:Intro}
Aerodynamic forces govern the performance and stability of flight vehicles.
Although the net aerodynamic force can be obtained by integrating pressure and viscous stresses over a surface, this information alone does not identify the surrounding flow processes responsible for loading~\citep{wu2018fundamental}.
Such an interpretation is particularly 
important in unsteady flows, where multiple force-producing mechanisms contribute simultaneously and may reinforce or oppose one another.
Relating these mechanisms to the instantaneous aerodynamic force can therefore reveal how their interaction produces the net loading, which is not readily apparent from the surface forces or flow-field evolution alone.

Classical aerodynamic theories provide useful interpretations of force generation within particular flow regimes.
In low-speed unsteady-airfoil theory, aerodynamic loading is commonly separated into circulatory and non-circulatory contributions~\citep{theodorsen1935general,garrick1936propulsion,vonkarman1938airfoil,leishman2006principles,taha2020high,limacher2018generalized}.
The former accounts for bound circulation and the influence of shed wake vorticity, whereas the latter represents the inertial response associated with accelerating the surrounding fluid.
At supersonic speeds, linearized theory and shock--expansion methods instead relate aerodynamic loading to pressure changes produced by compression and expansion waves.
These descriptions emphasize different aspects of force generation, but do not directly establish how the associated contributions combine when vortical motion, fluid acceleration, and compressible waves coexist.

Force-decomposition methods provide a means to examine these contributions by relating the surface loading to quantities distributed throughout the surrounding fluid.
\cite{quartapelle1983force} introduced an early formulation by projecting the momentum equation onto an auxiliary harmonic function.
\cite{chang1992potential} subsequently applied this approach to incompressible viscous flows and identified contributions associated with fluid acceleration and volumetric vorticity.
Later developments led to the Force Partitioning Method (FPM), which has been used to quantify loading associated with vortical structures in oscillating cylinders, pitching airfoils, and finite wings~\citep{zhang2015mechanisms,menon2021initiation,menon2021quantitative,menon2022contribution,chiu2023vorticity}, as well as wind-turbine tower sections~\citep{vimalkumar2024force}.
A recent review of vortex-induced aerodynamic force
formulations is provided by \citet{graham2024vortex}.
These applications demonstrate how force partitioning can connect instantaneous loading to specific structures and regions of the flow, but have predominantly considered incompressible configurations.

Extensions to compressible flow were developed by \cite{chang1996sources,chang1996analysis} and \cite{chang1998aerodynamic}.
In addition to the vorticity-related contribution present in the incompressible formulation, these approaches introduced a volumetric contribution associated with density gradients.
Applications to steady flows over cylinders, spheres, and delta wings connected the aerodynamic loading to regions containing shocks, boundary layers, separated shear layers, and compression and expansion processes.
These studies established a framework for interpreting force generation in compressible flows, but their restriction to steady configurations precluded examination of the relative timing of the different contributions.
Although alternative formulations have extended aerodynamic
force decomposition to unsteady compressible flows~\citep{gariepy2013generalization,liu2014longitudinal,
toubin2015development,toubin2016improved,kang2018minimum,
minervino2024aerodynamic}, the temporal
relationships among acceleration-related, vortical, and
compressibility-induced loading, including when these contributions reinforce or oppose one another, have not been systematically examined.


This investigation examines these relationships in the context of unsteady pressure-drag generation, using a compressible FPM formulation that remains applicable across Mach numbers, including the incompressible limit.
Specifically, we seek to (i) quantify the relative magnitudes and phases of the principal force contributions, (ii) identify the flow structures and regions responsible for their reinforcement or opposition, (iii) determine whether relationships observed in one configuration persist in a substantially different flow environment, and (iv) implement the diagnostic using native capabilities available in general-purpose CFD solvers.

To this end, we consider three configurations with increasing Mach number and flow complexity.
Case-A considers separated flow over a NACA~0012 airfoil at $M_\infty=0.4$, wherein the intrinsic instability of the separated shear layer produces large fluctuations in the aerodynamic loading~\citep{gautam2025compressibility,gautam2026intermittent}.
Case-B considers the same airfoil at $M_\infty=0.65$, where the dynamics of the separated shear layer coexist with compression and expansion waves.
The two airfoil configurations provide an opportunity to examine how the mechanisms of unsteady force generation change when vortex shedding is accompanied by increasingly significant compressibility effects.
Case-C considers supersonic retropropulsion (SRP) at $M_\infty=4.6$, wherein strong shock--shear-layer interactions provide an opportunity to examine whether similar relationships persist in a geometrically and dynamically distinct flow.
Additional details of the flow configurations and the numerical methods employed are provided in \S~\ref{sec:TestCases}.

A single momentum-based formulation, applicable across Mach numbers including the incompressible limit, is used throughout.
As shown later in $\S$\ref{sec:framework}, the decomposition separates the loading into contributions associated with local fluid acceleration, volumetric vorticity, density gradients, and viscous effects.
The first three provide analogues to the non-circulatory, circulatory, and compression- or expansion-induced mechanisms invoked in classical theories. 
The formulation thereby provides a means of examining the force-producing mechanisms invoked in classical aerodynamic theories within a common framework, while retaining their definitions from the governing momentum equation.

The auxiliary potential required by the decomposition is obtained by exploiting the mathematical equivalence between its governing Laplace equation and a steady diffusion problem.
This calculation is performed using native capabilities in STAR-CCM+, while the subsequent force partitioning is evaluated either in-house or within STAR-CCM+.
In the latter implementation, the required gradients, source terms, and spatial integrals are constructed using native field-function and integration operations, allowing the force contributions to be evaluated as the simulation advances.
The two workflows accommodate externally generated flow solutions as well as simulations performed entirely within STAR-CCM+.
The results presented in $\S$~\ref{sec:results} assess the accuracy of the force reconstruction and examine the spatial origins and temporal relationships of the individual force contributions.
Concluding remarks are made in \S~\ref{sec:Conclusions}.

\section{Test Configurations}
\label{sec:TestCases}
As outlined in $\S$~\ref{sec:Intro}, three test configurations are considered in the present study to examine the mechanisms underlying aerodynamic force generation across different flow regimes.
For each configuration, the flow equations are solved on sufficiently resolved computational meshes, and the resulting flow fields serve as numerical reference solutions for assessing the FPM.
Since the primary objective is to reconstruct the instantaneous pressure forces from a given flow field and identify their underlying physical sources, the accuracy of the force reconstruction is of greater relevance than the predictive fidelity of the simulation relative to experimental measurements.
The pressure forces obtained through direct surface integration of the numerical solutions therefore provide the benchmark against which the FPM is evaluated.
The freestream conditions and principal numerical parameters for all three configurations are summarized in Table~\ref{tab:CFD_Run_Matrix}.
\begin{table*}
\centering
\caption{Simulation matrix for demonstration cases considered in the present study.}
\label{tab:CFD_Run_Matrix}

\begin{tabular}{c c c c}
\toprule
\textbf{Parameter} & \textbf{Case A} & \textbf{Case B} & \textbf{Case C} \\
\midrule
Geometry & NACA 0012 & NACA 0012 & SRP \\
Mach number, $M_\infty$ & 0.40 & 0.65 & 4.60 \\
Angle of attack, $\alpha$ & $5^\circ$ & $5^\circ$ & $0^\circ$ \\
Reynolds number, $Re$ & $5 \times 10^4$ & $8.1 \times 10^4$ & $1.5 \times 10^6$ \\
Freestream velocity, $U_\infty$ ($\mathrm{m\,s^{-1}}$) & 138.88 & 225.68 & 741.80 \\
Freestream density, $\rho_\infty$ ($\mathrm{kg\,m^{-3}}$) & 0.185 & 0.185 & 0.0289 \\
Freestream temperature, $T_\infty$ (K) & 300 & 300 & 64.72 \\
Freestream pressure, $P_\infty$ (kPa) & 15.895 & 15.895 & 0.536 \\
Reference length, $L_\text{ref}$ (m) & 0.036 & 0.036 & 0.0635 \\
Time step, $\Delta t$ (s) & $5 \times 10^{-7}$ & $5 \times 10^{-7}$ & $2 \times 10^{-8}$ \\
Dimensionality & 2D & 2D & Axisymmetric \\
\bottomrule
\end{tabular}
\label{tab:CFD_Run_Matrix}
\end{table*}

\subsection{Case A: Low-Subsonic Airfoil ($M_\infty=0.4$)}
\label{sec:TestCaseA}
\begin{figure}[!h]
    \centering
    \includegraphics[width=\linewidth]
    {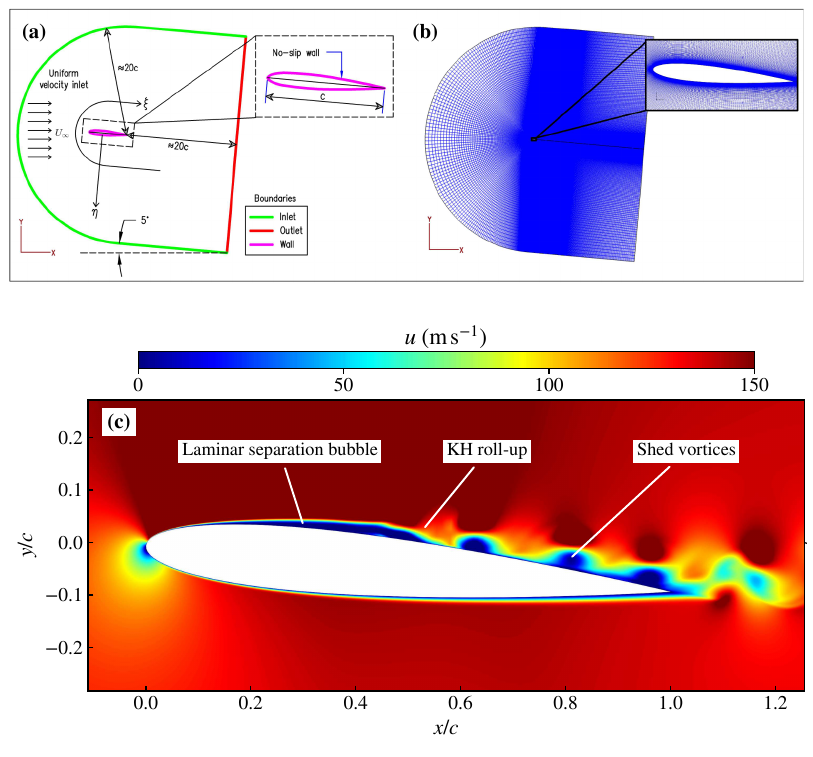}
    \caption{Case-A: (a) computational domain, (b) computational mesh and near-wall refinement, and (c) instantaneous streamwise velocity field highlighting the laminar separation bubble, shear-layer roll-up, and vortex shedding.}
    \label{fig:Mach04grid}
\end{figure}

The first configuration considers a NACA~0012 airfoil at $5^\circ$ angle of attack, with a chord length of $0.036\,\mathrm{m}$ and a freestream Mach number of $M_\infty=0.4$. 
The flow solution is obtained using an in-house parallel CFD solver that solves the two-dimensional compressible Navier--Stokes equations in generalized curvilinear coordinates. 
The computational domain consists of a body-fitted C-grid extending approximately 20 chord lengths from the trailing edge, as shown in Figs.~\ref{fig:Mach04grid}a and~b. 
The grid contains $1901\times501$ points, with refinement near the airfoil surface to resolve the boundary layer.
Freestream conditions are imposed at the outer boundaries, while the airfoil surface is treated as a no-slip, adiabatic wall.

The spatial discretization employs a fourth-order compact scheme~\citep{lele1992compact,gaitonde1998high} with a sixth-order Pad\'e-type filter~\citep{gaitonde2000pade}, while time integration uses a second-order implicit diagonalized Beam--Warming scheme~\citep{pulliam1981diagonal,beam1978implicit}.
Additional details of the flow simulation are provided in~\cite{gautam2025compressibility,gautam2026intermittent} including mesh independence studies and comparisons with benchmark DNS results~\citep{jones2008direct}.

The general flow topology is illustrated by the instantaneous streamwise velocity field in Fig.~\ref{fig:Mach04grid}c.
The flow accelerates around the leading edge before encountering an adverse pressure gradient on the suction surface, causing the laminar boundary layer to separate.
The separated flow reattaches near mid-chord, creating a laminar separation bubble.
The associated inflectional shear layer is susceptible to Kelvin--Helmholtz (KH) instability, leading to its cyclic roll-up and the shedding of vortices that convect downstream along the suction surface.
The shedding of these vortices give rise to recurring fluctuations in the aerodynamic loading~\citep{jones2008direct,yarusevych2009vortex}. 
Occasional merging of vortices near the trailing edge, however, produces intermittent excursions in the pressure drag~\citep{gautam2025compressibility,gautam2026intermittent}.
These dynamics motivate the present investigation of the interplay between vorticity-induced and local-acceleration forces in a flow characterized by relatively weak compressibility effects.

\subsection{Case-B: Moderate-Subsonic Airfoil ($M_\infty=0.65$)}
\label{sec:TestCaseB}

The second configuration considers the same NACA~0012 airfoil at an angle of attack of $5^\circ$, with the freestream Mach number increased to $M_\infty=0.65$.
The freestream density and temperature are retained from Case-A, resulting in a chord-based Reynolds number of $8.125\times10^4$.
This configuration provides a flow environment in which boundary-layer separation and vortex shedding are accompanied by significant compressibility effects.

\begin{figure}[!h]
    \centering
    \includegraphics[width=\linewidth]
    {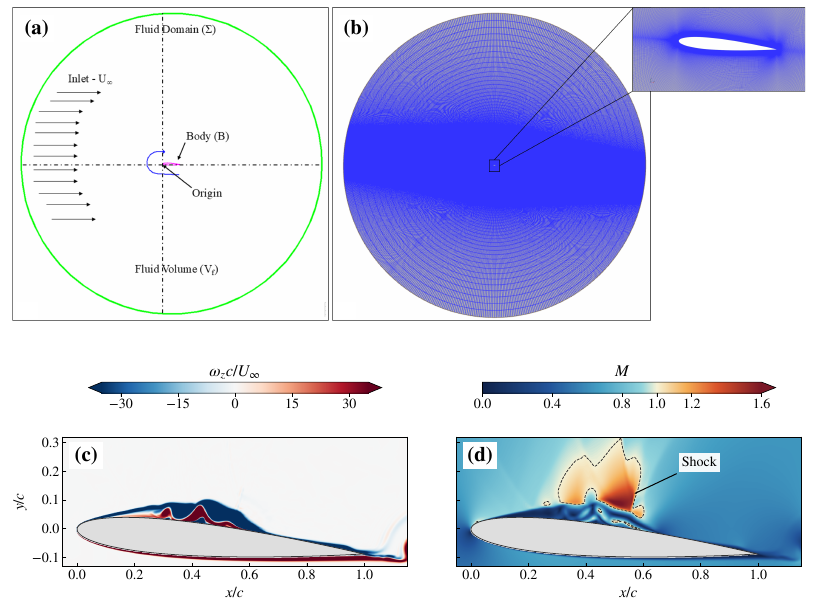}
    \caption{Case-B: (a) computational domain, (b) computational
    mesh and near-wall refinement, and instantaneous distributions
    of (c) spanwise vorticity and (d) Mach number.
    Dashed contours denote the sonic line ($M=1$).}
    \label{fig:airfoil_transonic}
\end{figure}

Unlike Case-A, the flow simulation is performed in STAR-CCM+ using a finite-volume discretization of the two-dimensional compressible Navier--Stokes equations.
The computational domain, shown in Fig.~\ref{fig:airfoil_transonic}a, consists of a body-fitted O-grid with $811\times477$ grid points, with the outer boundary located approximately 94 chord lengths from the airfoil.
The mesh is refined in the vicinity of the airfoil (Fig.~\ref{fig:airfoil_transonic}b) to resolve the boundary layer, separated shear layer, and near wake.
No-slip, adiabatic boundary conditions are imposed on the airfoil, while freestream conditions are prescribed at the outer boundary.

The convective fluxes are discretized using a third-order MUSCL reconstruction~\citep{vanleer1979towards} with Roe flux-difference splitting~\citep{roe1981approximate}, while the viscous fluxes are evaluated using second-order central differencing.
Time integration is performed using a second-order implicit scheme with inner iterations.

The general flow topology is illustrated through instantaneous distributions of vorticity and Mach number in Figs.~\ref{fig:airfoil_transonic}c,d.
As in Case-A, the separated shear layer on the suction surface undergoes KH instability, resulting in its cyclic roll-up and the shedding of vortices.
At the higher freestream Mach number, however, the acceleration of the flow over the separated shear layer produces local supersonic regions despite the subsonic freestream conditions.
The subsequent compression of the flow through a shock is evident in Fig.~\ref{fig:airfoil_transonic}d.

The growth and roll-up of the separated shear layer continually modify the flow acceleration over it, leading to variations in the extent of the supersonic regions and the position and strength of the associated shocks,  typical of unsteady transonic airfoil flows~\citep{szubert2015shock,moise2022large,moise2024connecting,jia2024transonic}.
The vortex-shedding process is thus accompanied by the generation and propagation of compression and expansion waves.
Unlike Case-A, where the unsteadiness is predominantly associated with vortical motion, the present configuration provides a setting for examining how vortical and wave-related mechanisms interact to determine the instantaneous pressure drag.

\subsection{Case-C: Supersonic Retropropulsion ($M_\infty=4.6$)}
\label{sec:TestCaseC}

The final configuration considers supersonic retropropulsion over a $70^\circ$ sphere-cone blunt body of diameter $D=0.127\,\mathrm{m}$, fitted with a single centerline converging--diverging nozzle.
The Mach~4.6 freestream is directed along the positive $x$-direction, while a supersonic jet issuing from the
nozzle is directed upstream against the oncoming flow.
The nozzle has a throat diameter of $0.00635\,\mathrm{m}$ and an exit diameter of $0.0127\,\mathrm{m}$, corresponding to an exit-to-throat area ratio of four.
The interaction between the opposing supersonic streams governs the shock structure, jet penetration, and pressure loading on the forebody.

\begin{figure}[!h]
    \centering
    \includegraphics[width=\linewidth]
    {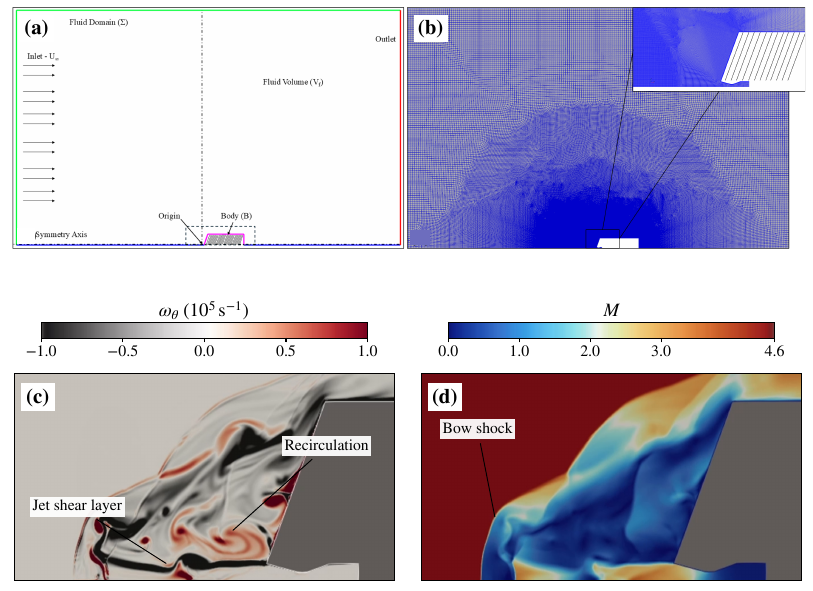}
      \caption{Case-C: (a) computational domain,
    (b) computational mesh and refinement near the
    forebody and nozzle exit, and instantaneous distributions
    of (c) azimuthal vorticity and (d) Mach number.}
    \label{fig:SRP_STAR}
\end{figure}

The geometry and freestream conditions are based on Run~165 of the NASA Langley SRP experiments~\citep{berry2011supersonic}. 
The computational domain and mesh refinement near the blunt body and nozzle exit are illustrated in Figs.~\ref{fig:SRP_STAR}a,b, respectively.
The mesh density is comparable to that employed by \citet{dambrosio2021numerical} in their numerical investigations of supersonic retropropulsion using the same flow solver.
However, unlike their computational configuration, in which the domain is truncated downstream of the forebody, the present domain includes the complete body, including the downstream cylindrical section.
This extension enables the auxiliary-potential problem described in $\S$~\ref{sec:framework} to be formulated over the complete body surface, with consistent Neumann boundary conditions on the body and outer boundaries.
The convective fluxes are discretized using a third-order MUSCL reconstruction with AUSM+ flux splitting, while the viscous fluxes are evaluated using second-order central differencing.
Time integration is performed using a second-order implicit scheme.

The jet operating conditions are modified from those of the reference experiment to establish the long-penetration mode (LPM), which is characterized by pronounced unsteadiness of the jet and bow-shock system, as documented in previous investigations~\citep{fujita2002three,daso2009dynamics,guo2023unsteady}.
The instantaneous flow topology associated with the LPM is illustrated in Figs.~\ref{fig:SRP_STAR}c,d.
The counterflowing jet penetrates upstream of the forebody, displacing the bow shock and establishing a complex system of compression and expansion waves within and around the jet column.
The oncoming freestream decelerates through the bow shock and is deflected around the jet, establishing an extensive region of subsonic flow upstream of the forebody.

The large velocity difference between the counterflowing jet and the surrounding fluid gives rise to an unstable shear layer, which undergoes roll-up and vortex shedding.
The jet shear layer, together with the forebody, encloses a recirculation region within which large-scale vortical structures evolve.
Variations in jet penetration and the evolution of these vortical structures are accompanied by deformation and displacement of the bow shock.
The instantaneous pressure loading on the forebody is therefore influenced by both the vortical dynamics within the recirculation region and the unsteady compression and expansion processes associated with the shock system.


Despite their substantial differences in geometry and Mach number, Cases-B and C share an important physical feature: the presence of unstable shear layers bounding regions of recirculating flow, whose evolution is coupled to an unsteady shock system.
Case-C thus provides an opportunity to examine whether the relationships between vortical and wave-related force contributions identified in the airfoil configuration persist in a fundamentally different flow environment.

\section{Force Partitioning Framework and Numerical Implementation}
\label{sec:framework}

The present framework follows the compressible force decomposition developed by \cite{chang1996sources,chang1996analysis} and \cite{chang1998aerodynamic}.
Its application involves two principal operations: computing a geometry-dependent auxiliary potential and evaluating force contributions from the instantaneous flow field.
The auxiliary potential provides a common spatial weighting for the contributions associated with local fluid acceleration, vorticity, density gradients, and viscous effects.
The governing formulation is described below, followed by its implementation for both in-house analysis and solver-native force evaluation.

\subsection{Auxiliary potential} \label{sec:potential}

\begin{figure}[!h]
    \centering
    \includegraphics[width=0.6\linewidth]{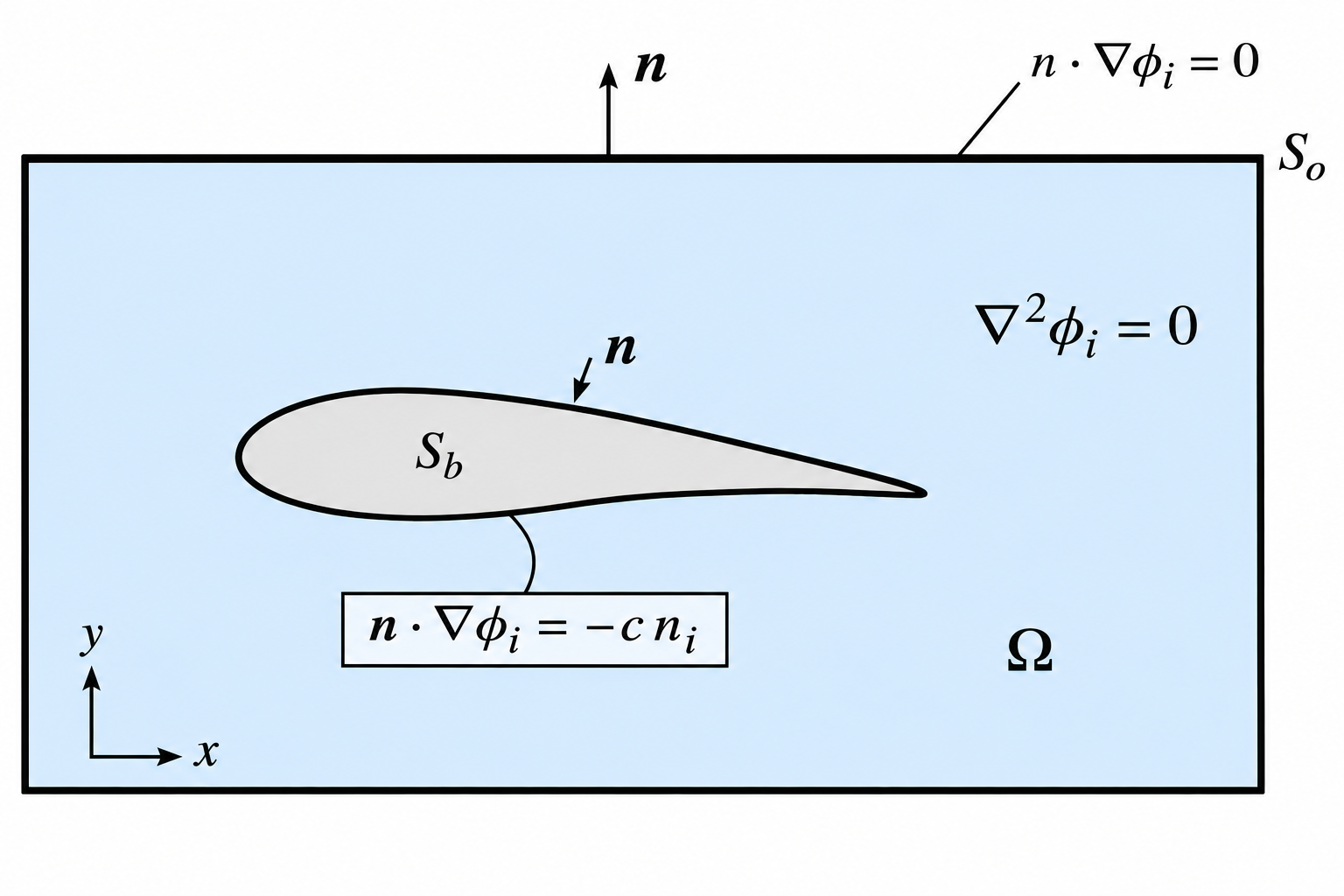}
    \caption{Schematic of the fluid domain and boundary conditions used to compute the auxiliary potential $\phi_i$.}
    \label{fig:auxiliary_domain}
\end{figure}

Consider a stationary body, as illustrated in Fig.~\ref{fig:auxiliary_domain}, with surface $S_b$
immersed in a fluid domain $\Omega$, bounded externally by $S_o$.
The unit normal $\boldsymbol{n}$ is directed outward from the fluid domain and therefore points into the body on $S_b$.

Following \citet{chang1996sources,chang1996analysis}, the auxiliary potential $\phi_i$ is associated with a hypothetical potential flow generated by translating the body at a prescribed velocity $\boldsymbol{c}=-c\boldsymbol{e}_i$, where $c$ is the velocity magnitude and $\boldsymbol{e}_i$ denotes the Cartesian direction of the force component of interest.
The auxiliary potential satisfies the Laplace equation
\begin{equation}
    \nabla^2\phi_i=0
    \qquad \text{in } \Omega,
    \label{eq:potential_laplace}
\end{equation}
subject to 
\begin{equation}
    \boldsymbol{n}\cdot\nabla\phi_i =
    \begin{cases}
        -c n_i, & \text{on } S_b,\\
        0,      & \text{on } S_o,
    \end{cases}
    \label{eq:potential_bc}
\end{equation}
where $n_i=\boldsymbol{n}\cdot\boldsymbol{e}_i$.
Separate auxiliary potentials are computed for each force direction.
The prescribed speed $c$ sets the amplitude of $\phi_i$ but does not represent the velocity of the physical body or flow.


\subsection{Force decomposition} \label{sec:decomposition}
We focus our attention on the pressure contribution to the total aerodynamic force in  the present analysis. 
We rearrange the compressible momentum equations as
\begin{equation}
    \frac{\partial P}{\partial x_j}
    =
    -\rho\frac{\partial u_j}{\partial t}
    -\rho u_k\frac{\partial u_j}{\partial x_k}
    +\frac{\partial\tau_{jk}}{\partial x_k},
    \label{eq:momentum_rearranged}
\end{equation}
where $\rho$, $\boldsymbol{u}$, and $P$ denote the density, velocity, and pressure, respectively.
For a Newtonian fluid, the viscous stress tensor is
\begin{equation}
    \tau_{jk}
    =
    \lambda\vartheta\delta_{jk}
    +
    2\mu E_{jk},
    \label{eq:viscous_stress}
\end{equation}
where $\mu$ and $\lambda$ are the shear and second viscosity coefficients,
$\vartheta=\nabla\cdot\boldsymbol{u}$ is the velocity dilatation, and
\begin{equation}
    E_{jk}
    =
    \frac{1}{2}
    \left(
    \frac{\partial u_j}{\partial x_k}
    +
    \frac{\partial u_k}{\partial x_j}
    \right)
    \label{eq:strain_tensor}
\end{equation}
is the rate-of-strain tensor.
Here, $\delta_{jk}$ is the Kronecker delta.

Following \citet{chang1996sources,chang1996analysis} and \cite{chang1998aerodynamic}, Eq.~\ref{eq:momentum_rearranged} is multiplied by $\partial\phi_i/\partial x_j$, and integrated over the fluid domain:
\begin{equation}
    \int_{\Omega}
    \frac{\partial P}{\partial x_j}
    \frac{\partial\phi_i}{\partial x_j}\,\mathrm{d}V
    =
    \int_{\Omega}
    \left(
    -\rho\frac{\partial u_j}{\partial t}
    -\rho u_k\frac{\partial u_j}{\partial x_k}
    +\frac{\partial\tau_{jk}}{\partial x_k}
    \right)
    \frac{\partial\phi_i}{\partial x_j}\,\mathrm{d}V.
    \label{eq:momentum_projection}
\end{equation}
Using the divergence theorem, the left-hand side becomes
\begin{align}
    \int_{\Omega}
    \nabla P\cdot\nabla\phi_i\,\mathrm{d}V
    &=
    \int_{S_b\cup S_o}
    P\,\boldsymbol{n}\cdot\nabla\phi_i\,\mathrm{d}S
    -
    \int_{\Omega}
    P\nabla^2\phi_i\,\mathrm{d}V
    \nonumber\\
    &=
    -c\int_{S_b}P n_i\,\mathrm{d}S
    =
    -cF_{p,i},
    \label{eq:pressure_projection}
\end{align}
where $F_{p,i}$ is the pressure force exerted by the fluid on the body in direction $\boldsymbol{e}_i$.
The volume integral vanishes because $\nabla^2\phi_i=0$, while the homogeneous Neumann condition on $S_o$ eliminates the outer-boundary contribution. The prescribed Neumann condition on $S_b$ then relates the remaining surface integral directly to the pressure force on the body.

The right-hand side of Eq.~\ref{eq:momentum_projection} is subsequently rearranged to isolate contributions associated with local acceleration, density gradients,
vorticity, and viscous stresses.
For stationary no-slip body surfaces, the resulting pressure-force decomposition is
\begin{equation}
    F_{p,i}
    =
    F_i^{(I)}
    +
    F_i^{(II)}
    +
    F_i^{(III)}
    +
    F_i^{(IV)},
    \label{eq:FPM_total}
\end{equation}
where
\begin{subequations}
\label{eq:source_terms}
\begin{align}
    F_i^{(I)}
    &=
    \frac{1}{c}
    \int_{\Omega}
    \rho\frac{\partial\boldsymbol{u}}{\partial t}
    \cdot\nabla\phi_i\,\mathrm{d}V,
    \label{eq:ST1}
    \\[3pt]
    F_i^{(II)}
    &=
    \frac{1}{c}
    \int_{\Omega}
    \left[
    -\frac{1}{2}|\boldsymbol{u}|^2\nabla\rho
    -\rho(\boldsymbol{u}\times\boldsymbol{\omega})
    \right]
    \cdot\nabla\phi_i\,\mathrm{d}V,
    \label{eq:ST2}
    \\[3pt]
    F_i^{(III)}
    &=
    -\frac{1}{c}
    \int_{S_b}
    \kappa\vartheta
    \nabla\phi_i\cdot\boldsymbol{n}\,\mathrm{d}S
    +
    \frac{1}{c}
    \int_{S_b}
    \mu(\boldsymbol{n}\times\boldsymbol{\omega})
    \cdot\nabla\phi_i\,\mathrm{d}S,
    \label{eq:ST3}
    \\[3pt]
    F_i^{(IV)}
    &=
    \frac{1}{c}
    \int_{\Omega}
    \nabla\mu\cdot\boldsymbol{G}\cdot\nabla\phi_i\,\mathrm{d}V.
    \label{eq:ST4}
\end{align}
\end{subequations}
Here, $\boldsymbol{\omega}=\nabla\times\boldsymbol{u}$ is the vorticity,
$\kappa=\lambda+2\mu$, and $G_{jk}
    =
    2\vartheta\delta_{jk}
    +
    \epsilon_{jk\ell}\omega_{\ell}
    -
    2E_{jk}$.

The auxiliary-potential gradient enters each source term through
$\nabla\phi_i/c$, which provides a geometry-dependent spatial weighting for the force contribution in direction $\boldsymbol{e}_i$.
The contribution of a local flow quantity therefore depends on both its magnitude and its projection onto this field.
Since $\phi_i$ scales linearly with the prescribed speed $c$, this weighting field and the resulting force contributions are independent of the arbitrary speed scale.

The force contribution $F_i^{(I)}$ arises from local fluid acceleration and is closely related to the non-circulatory contribution in classical unsteady aerodynamics~\citep{leishman1997unsteady}.
The contribution $F_i^{(II)}$ encompasses the effects of density gradients and velocity--vorticity interactions.
These contributions are evaluated separately as
\begin{equation}
F_{i,\rho}
=
\frac{1}{c}
\int_{\Omega}
\mathcal{R}_i(\boldsymbol{x},t)\,\mathrm{d}V,
\qquad
\mathcal{R}_i
=
-\frac{1}{2}|\boldsymbol{u}|^2
\nabla\rho\cdot\nabla\phi_i,
\label{eq:density_force}
\end{equation}
and
\begin{equation}
F_{i,\omega}
=
\frac{1}{c}
\int_{\Omega}
\mathcal{V}_i(\boldsymbol{x},t)\,\mathrm{d}V,
\qquad
\mathcal{V}_i
=
-\rho(\boldsymbol{u}\times\boldsymbol{\omega})
\cdot\nabla\phi_i,
\label{eq:vorticity_force}
\end{equation}
such that $F_i^{(II)}=F_{i,\rho}+F_{i,\omega}$.
The density-gradient contribution captures the effects of spatial density variations associated with shocks, compression and expansion regions, and shear layers.
The vorticity-related contribution involves the density-weighted Lamb vector, $\rho(\boldsymbol{\omega}\times\boldsymbol{u})$, and captures the influence of vortical motion on the pressure force.
The Lamb vector also forms the basis of several alternative vortex-force formulations for viscous and compressible flows~\citep{mele2014aerodynamic,liu2014longitudinal, wu2018fundamental,minervino2024aerodynamic}.
In the present formulation, the auxiliary-potential gradient provides a geometry-dependent weighting of these volumetric force sources.

The contributions $F_i^{(III)}$ and $F_i^{(IV)}$ account for surface viscous-stress effects and spatial variations in shear viscosity, respectively.
Both describe viscous contributions to the pressure force and are distinct from the skin-friction force arising from tangential viscous traction on the body.
In the present investigation, we focus on $F_i^{(I)}$, $F_{i,\rho}$, and $F_{i,\omega}$ to elucidate the roles of local acceleration, density gradients, and vortical motion in aerodynamic force generation, and their connections to the non-circulatory, wave-related, and circulatory mechanisms. 

It is worth noting that although the present formulation is expressed for compressible flows, it naturally accommodates the incompressible limit.
For constant-density flows, the density-gradient contribution vanishes, while the remaining terms describe the contributions associated with local fluid acceleration, vorticity, and viscous effects.
The formulation thus provides a common framework for examining aerodynamic force generation in both incompressible and compressible flows.

\subsection{Numerical Implementation} \label{sec:implementation}
\subsubsection{Heat conduction analogy}
As stated previously in $\S$\ref{sec:Intro}, the auxiliary potential is computed in STAR-CCM+ using the mathematical equivalence between the Laplace equation and steady heat conduction.
For a stationary medium with no volumetric heat generation, the steady energy equation is
\begin{equation}
    \nabla\cdot(k\nabla T_i)=0,
    \label{eq:heat_conduction}
\end{equation}
where $k$ is the thermal conductivity.
In the auxiliary calculation, density, specific heat, and thermal conductivity are assigned constant unit values in the solver's SI unit system.
With $k=1$, Eq.~\eqref{eq:heat_conduction} reduces to
\begin{equation}
    \nabla^2 T_i=0,
    \label{eq:temperature_laplace}
\end{equation}
which has the same form as Eq.~\eqref{eq:potential_laplace}.

The numerical values of the auxiliary potential and its gradient are obtained from the auxiliary temperature field through
\begin{equation}
    \phi_i \equiv T_i-T_{\mathrm{ref}},
    \qquad
    \nabla\phi_i \equiv \nabla T_i,
    \label{eq:temperature_mapping}
\end{equation}
where $T_{\mathrm{ref}}$ is an arbitrary reference temperature.
The temperature field serves only as an auxiliary scalar and is unrelated to the temperature of the physical flow.


The boundary conditions in Eq.~\eqref{eq:potential_bc} are imposed through prescribed heat fluxes.
Using Fourier's law and the numerical mapping in Eq.~\eqref{eq:temperature_mapping}, the required outward conductive heat flux on the body is
\begin{equation}
    q_i
    =
    -k\boldsymbol{n}\cdot\nabla T_i
    =
    kc n_i.
    \label{eq:temperature_flux_bc}
\end{equation}
The outer boundary is assigned zero heat flux.
The boundary-normal components are accessed through the built-in field function \texttt{\$\$normal} in STAR-CCM+. 
The components \texttt{\$\$normal[0]} and \texttt{\$\$normal[1]} correspond to the $x$- and $y$-directions, respectively, and are used for the drag- and lift-direction auxiliary potentials.

Thus, for prescribed $c$, the auxiliary potential depends only on the body geometry, its orientation, and the computational boundaries, and is independent of the instantaneous flow solution.
Since the bodies and domains considered here remain fixed ($\S$\ref{sec:TestCases}), the auxiliary problem is solved once for each force direction.
The resulting gradient field is stored and reused throughout the time-dependent force analysis.

\begin{figure}[!h]
    \centering
    \includegraphics[width=\linewidth]
    {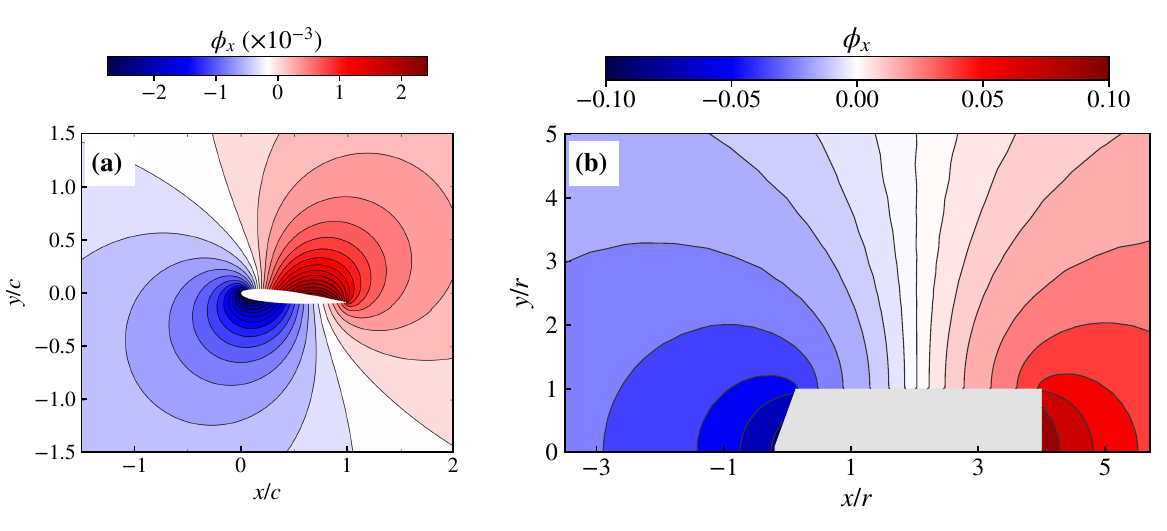}
    \caption{Auxiliary potential $\phi_x$ associated with the
    drag direction for (a) the NACA~0012 airfoil and
    (b) the axisymmetric blunt body.}
    \label{fig:auxiliary_potentials}
\end{figure}

Figure~\ref{fig:auxiliary_potentials} shows the auxiliary potential $\phi_x$ associated with the drag direction for the airfoil and axisymmetric blunt-body configurations described previously in $\S$~\ref{sec:TestCases}.
The dipolar distribution of the auxiliary potential around the airfoil, obtained here through the heat-conduction analogy, is consistent with that obtained by directly solving the
auxiliary Laplace equation in previous studies~\citep{chiu2023vorticity}.
The potential can be interpreted, up to normalization, as the velocity potential associated with an irrotational flow induced by translating the body opposite to the direction of the force under consideration~\citep{chang1996analysis}.
The pronounced spatial variations near the leading and trailing edges of the airfoil and along the forebody and aft-facing surfaces of the blunt body reflect the geometric sensitivity of the pressure drag to disturbances in the surrounding flow.
The gradient of the potential decays rapidly away from the body, thereby assigning greater weight to force-producing mechanisms in its vicinity~\citep{chang1996analysis}.
Since the auxiliary potential depends on the geometry and the prescribed force direction, rather than the instantaneous flow field, it remains invariant in time for the stationary configurations considered here.

In both implementations, the auxiliary potential is computed on the same computational mesh as the flow solution, thereby avoiding the errors associated with interpolation between different computational grids.

\subsubsection{Calculation of Force Integrals}

Two approaches are employed to evaluate the volume and surface integrals appearing in Eq.~\eqref{eq:source_terms},
depending on the spatial discretization of the underlying flow solver.
For the simulations performed in STAR-CCM+, the computed auxiliary potential is imported into the flow simulation as a spatial data table and accessed using the native \texttt{interpolatePositionTable}() function.
The individual force integrands are constructed using user-defined field functions.
To evaluate the local-acceleration contribution, a field history monitor retains the velocity field at successive physical time steps, allowing the temporal derivative of velocity to be approximated on the fly.
The resulting force contributions can thus be evaluated and monitored as the flow simulation advances.

Since STAR-CCM+ employs a finite-volume discretization, the volume integrals are evaluated by summing the product
of each force integrand and the corresponding cell volume over the computational domain:
\begin{equation}
    F_i^{(k)}
    \approx
    \frac{1}{c}
    \sum_{m=1}^{N_c}
    g_i^{(k)}(\boldsymbol{x}_m,t)\,\Delta V_m,
    \qquad k\in\{\mathrm{I,II,IV}\},
    \label{eq:FPM_FVM}
\end{equation}
where $g_i^{(k)}$ denotes the corresponding volume integrand in Eq.~\eqref{eq:source_terms}, $\boldsymbol{x}_m$ is the centroid of the $m$th computational cell, $\Delta V_m$ is its volume, and $N_c$ is the total number of cells in the integration domain.
The cell volumes are obtained using the built-in \texttt{Volume} field function.
The surface integrals are evaluated analogously using the corresponding boundary-face areas.
For planar configurations, the integrations are performed per unit span.
For axisymmetric configurations, the radial weighting is inherently incorporated in the cell volumes provided by STAR-CCM+, which correspond to a sector of unit radian.
Integration over the full circumference introduces a factor of $2\pi$, which cancels upon normalization when the reference area is defined consistently.

For simulations performed using the in-house finite-difference solver, the auxiliary potential data are exported from STAR-CCM+ at the vertices of the original structured curvilinear grid.
The auxiliary-potential gradients and instantaneous flow variables are combined at the corresponding grid locations to construct the force integrands.
Transformation of the volume integral into the computational coordinate system $(\xi,\eta)$ yields
\begin{equation}
    F_i^{(k)}
    =
    \frac{1}{c}
    \int_{\Omega_\xi}
    g_i^{(k)}(\xi,\eta,t)\,
    J\,\mathrm{d}\xi\,\mathrm{d}\eta,
\end{equation}
where
\begin{equation}
    J =
    \left|
    \frac{\partial(x,y)}{\partial(\xi,\eta)}
    \right|
\end{equation}
is the physical-space Jacobian of the coordinate transformation, obtained from the grid metrics available in the in-house solver.
The integral is approximated numerically as
\begin{equation}
    F_i^{(k)}
    \approx
    \frac{1}{c}
    \sum_{m=1}^{N_\xi}
    \sum_{n=1}^{N_\eta}
    g_{i,mn}^{(k)}\,J_{mn}
    \Delta\xi\,\Delta\eta,
    \label{eq:FPM_FDM}
\end{equation}
where $\Delta\xi$ and $\Delta\eta$ are the grid spacings in the computational coordinate system.
The surface integrals are similarly evaluated using the corresponding physical boundary-segment lengths.


\section{Results and Discussion} \label{sec:results}

The results are organized around two aspects of aerodynamic force generation.
First, Case-A is used to examine the interplay between local acceleration and vorticity-related force contributions and their connections to the non-circulatory and circulatory mechanisms of classical unsteady aerodynamics.
The analysis is subsequently extended to compressible flow regimes using Cases-B and C, with particular emphasis on the relative roles of density gradients and vortical motion in the generation of instantaneous aerodynamic forces.
Throughout this section, the FPM reconstruction is compared with the pressure component of the aerodynamic force obtained directly from the CFD surface-pressure distribution.

\subsection{Interplay between Circulatory and Non-Circulatory Force Contributions}
\label{sec:Circulatory}

\begin{figure}[!h]
    \centering
    \includegraphics[width=\linewidth]
    {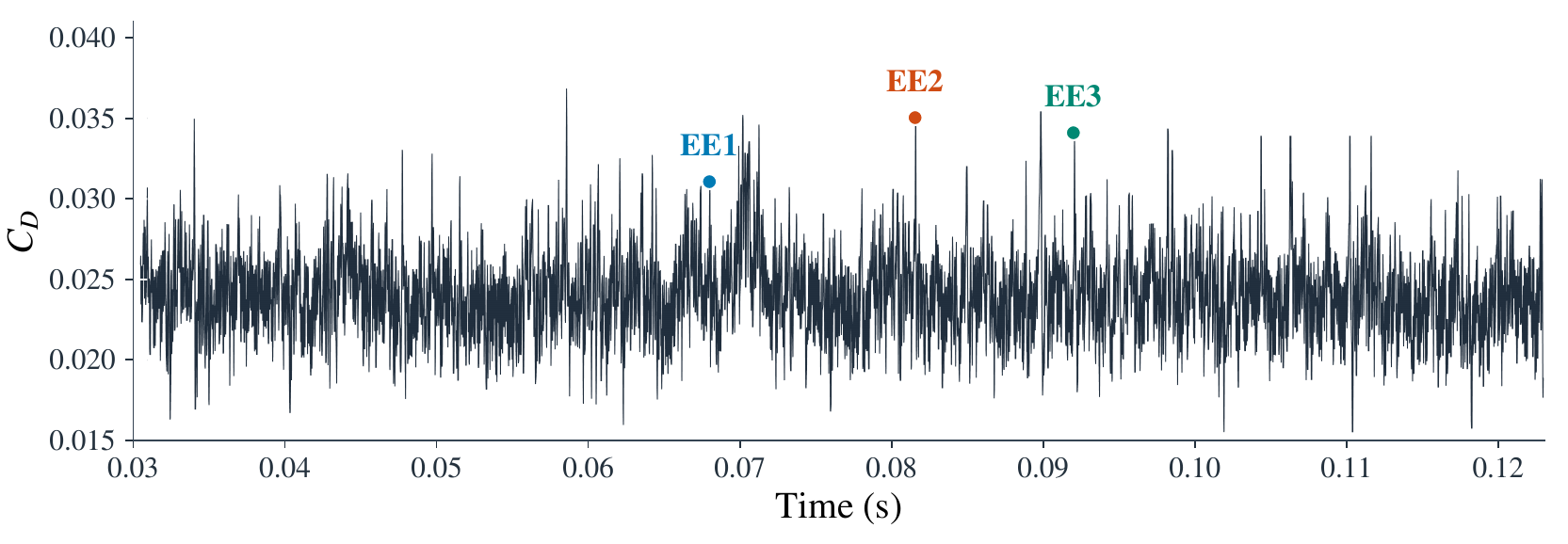}
    \caption{Temporal evolution of the pressure-drag coefficient
    for Case-A, highlighting the three extreme events considered
    in the present analysis.}
    \label{fig:CaseA_CD}
\end{figure}

Case-A provides a setting for examining the interplay between local acceleration and vortical motion in aerodynamic force generation.
Figure~\ref{fig:CaseA_CD} shows the stochastic fluctuations in the pressure-drag coefficient, characterized by intermittent excursions to substantially higher values.
The flow mechanisms underlying these extreme events were previously investigated by \citet{gautam2025compressibility,gautam2026intermittent},
who established their association with vortex-merging at the trailing edge of the airfoil.
Of particular interest here is whether the temporal evolution of the pressure drag can be explained solely in terms of vorticity-induced forces.
Three representative extreme events, highlighted in Fig.~\ref{fig:CaseA_CD}, are selected for the FPM analysis:
EE1 ($0.0670$--$0.0675\,\mathrm{s}$), EE2 ($0.0806$--$0.0810\,\mathrm{s}$), and EE3 ($0.0919$--$0.0923\,\mathrm{s}$).

\subsubsection{Pressure-Drag Reconstruction and Temporal Evolution}
\label{sec:EE_reconstruction}
\begin{figure}[!h]
    \centering
    \includegraphics[width=\linewidth]
    {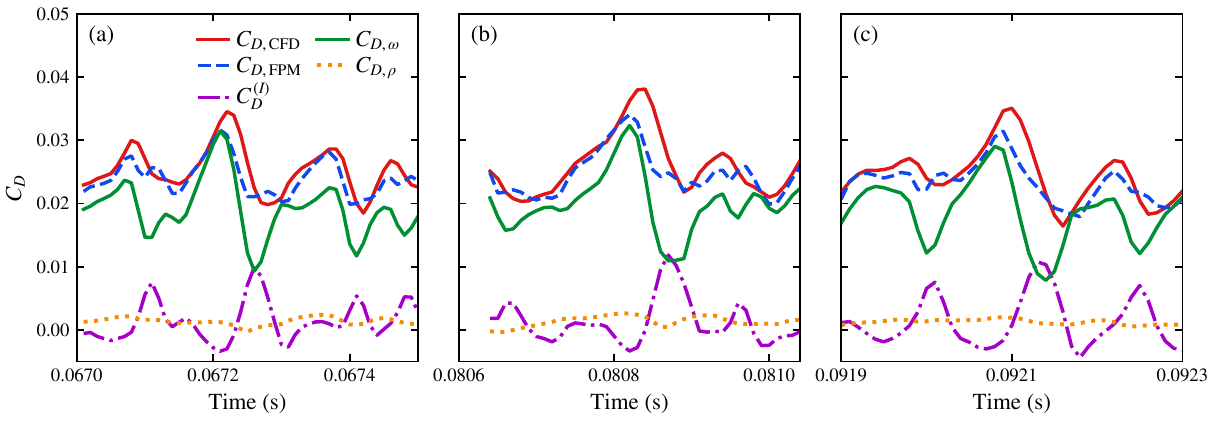}
    \caption{Case-A: Pressure-drag reconstruction and individual FPM contributions for (a) EE1, (b) EE2, and (c) EE3.}
    \label{fig:EE_FPM}
\end{figure}

Figure~\ref{fig:EE_FPM} compares the pressure-drag coefficient reconstructed using FPM with that obtained directly from the CFD solution, together with the individual contributions associated with local acceleration ($C_D^{(I)}$), vorticity ($C_{D,\omega}$), and density gradients ($C_{D,\rho}$).
The FPM reconstruction captures the temporal trends in the pressure-drag coefficient reasonably well across all three extreme events, with event-averaged errors of approximately $5\%$, as summarized in Table~\ref{tab:all_EE}.

\begin{table}
\centering
\caption{Case-A: Event-averaged pressure-drag coefficients and selected FPM
contributions. Percentages in parentheses are relative to
$\overline{C_{D,\mathrm{FPM}}}$, which includes Source Terms~I--IV.}
\label{tab:all_EE}
\setlength{\tabcolsep}{5pt}
\begin{tabular}{ccccccc}
\toprule
& \multicolumn{3}{c}{Pressure-drag reconstruction}
& \multicolumn{3}{c}{Individual force contributions} \\
\cmidrule(lr){2-4}
\cmidrule(lr){5-7}
\textbf{Event} &
$\overline{C_{D,\mathrm{CFD}}}$ &
$\overline{C_{D,\mathrm{FPM}}}$ &
\textbf{Error (\%)} &
$\overline{C_D^{(I)}}$ &
$\overline{C_{D,\omega}}$ &
$\overline{C_{D,\rho}}$ \\
\midrule
EE1 & 0.0253 & 0.0241 & 4.86
& 0.0014 (5.8\%) & 0.0192 (79.7\%) & 0.0014 (5.8\%) \\
EE2 & 0.0261 & 0.0247 & 5.26
& 0.0012 (4.9\%) & 0.0200 (81.0\%) & 0.0014 (5.7\%) \\
EE3 & 0.0246 & 0.0233 & 5.27
& 0.0013 (5.6\%) & 0.0186 (79.8\%) & 0.0013 (5.6\%) \\
\bottomrule
\end{tabular}
\end{table}

As expected, the vorticity-induced contribution dominates the pressure drag, accounting for approximately $80\%$ of the event-averaged reconstructed coefficient for all three
events. 
This observation is in agreement with previous applications of FPM to incompressible flows, wherein the vortex-induced contribution, albeit defined through a different formulation,
has been shown to dominate the aerodynamic loading~\citep{menon2021significance}.
The contribution associated with density gradients accounts for only approximately $5$--$6\%$ of the event-averaged pressure drag reconstructed using FPM, consistent with the
relatively weak compressibility effects at this Mach number.

A closer examination of the instantaneous contributions in Fig.~\ref{fig:EE_FPM}, however, reveals an interesting interplay between the vorticity-induced and local acceleration forces.
For each extreme event, the rapid increase in the vorticity-induced drag is followed by a pronounced reduction.
The latter is accompanied by a corresponding increase in $C_D^{(I)}$, which partially offsets the reduction in $C_{D,\omega}$ and moderates the fluctuations in the
instantaneous pressure drag.
It is worth noting that this competing behavior is not restricted to the extreme events themselves.
Similar variations occur during the passage of individual vortices through the trailing-edge region under nominal shedding conditions.
Thus, despite its relatively small event-averaged contribution, local fluid acceleration plays a significant role in determining the instantaneous aerodynamic loading.

\subsubsection{Force Maps}
\begin{figure}[!h]
    \centering
    \includegraphics[width=\linewidth]{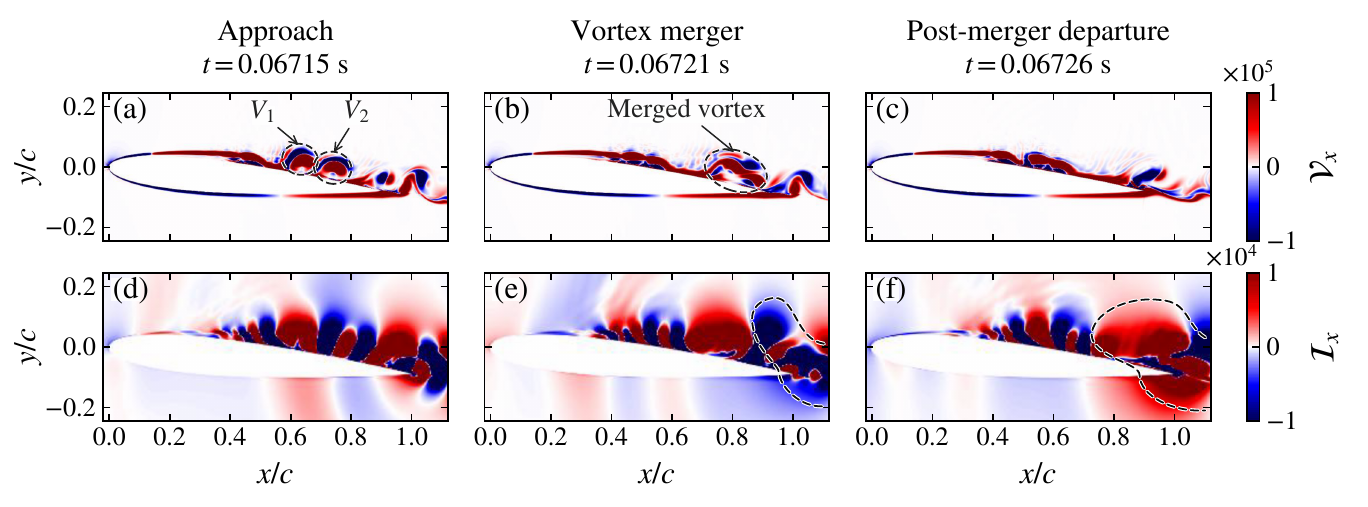}
    \caption{Case-A: Evolution of the vorticity-induced (a--c) and local-acceleration (d--f) force maps during vortex merging associated with EE1.}
    \label{fig:EEmerger}
\end{figure}

To identify where the competing contributions originate, we examine the spatial distributions of the vorticity-related and local-acceleration force integrands near the minima in $C_{D,\omega}$.
A positive value marks a region that increases the instantaneous pressure drag and vice versa.
We refer to these integrands as force maps in the remainder of this manuscript.
Figure~\ref{fig:EEmerger} shows these force maps at three representative time instances.
The vorticity-induced force maps (Figs.~\ref{fig:EEmerger}a-c) reveal that the vortices generated through KH instability of the separated shear layer are associated with positive contributions to the pressure drag.
These contributions are concentrated within the vortical structures, with regions of negative contribution along their peripheries.
Of particular interest are the two vortices, denoted by $V_1$ and $V_2$ in Fig.~\ref{fig:EEmerger}a, which exhibit distinct positive drag signatures.
As these vortices convect downstream and undergo merging (Fig.~\ref{fig:EEmerger}b), their individual positive force signatures coalesce into a larger region of positive
contribution, coinciding with the peak in $C_{D,\omega}$ in Fig.~\ref{fig:EE_FPM}a.
This is consistent with the findings of \citet{gautam2025compressibility,gautam2026intermittent}, who identified vortex interactions near the trailing edge and the associated amplification of surface suction as
mechanisms underlying extreme drag events in transitional
airfoil flows.
The force maps complement these observations by identifying the spatial origin of the aerodynamic force associated
with the vortex-merging process.

As the merged vortex subsequently convects toward the
trailing edge (Fig.~\ref{fig:EEmerger}c), its positive
force signature diminishes, while a region of negative
contribution emerges.
This redistribution of the vorticity-induced force
contributions accompanies the pronounced reduction in
$C_{D,\omega}$ following the extreme event.

The local-acceleration force maps (Fig.~\ref{fig:EEmerger}d--f)
exhibit alternating regions of positive and negative
contribution that extend beyond the vortical structures.
These signatures reflect the response of the surrounding
fluid to the time-varying velocity field induced by the
vortices.
During the merger (Fig.~\ref{fig:EEmerger}e), a spatially
extensive region of negative contribution develops around
the trailing edge and in the near wake, as highlighted by the dashed outline.
This reduces $C_D^{(I)}$ and partially offsets the increase
in vorticity-induced drag.
As the merged vortex departs from the trailing-edge region
(Fig.~\ref{fig:EEmerger}f), this force signature reverses
sign, giving rise to a substantial positive contribution
to the pressure drag.
The resulting increase in $C_D^{(I)}$ compensates for
approximately $60\%$ of the reduction in $C_{D,\omega}$,
thereby moderating the temporal fluctuations in the
pressure drag.

\subsubsection{Physical Interpretation}

The force maps and temporal variations shown above demonstrate that the instantaneous pressure drag during the extreme events results from a competition between vorticity-induced and local-acceleration contributions.
This competition can be interpreted in terms of the classical decomposition of unsteady aerodynamic loading into circulatory and non-circulatory components.
In classical theory, the circulatory component is set by the bound circulation and the shed wake vorticity, which are linked through the Kutta condition and Kelvin's theorem~\citep{theodorsen1935general,vonkarman1938airfoil,leishman2006principles}.
The non-circulatory component is set by the acceleration of the fluid around the body.
The two FPM contributions are analogous to these components.
The vorticity-induced term $C_{D,\omega}$, which arises from the Lamb vector, corresponds to the circulatory loading.
The local-acceleration term $C_D^{(I)}$ corresponds to the non-circulatory loading.

The present configuration differs from the classical problem in two respects.
First, the classical framework was developed for lift, whereas the quantity examined here is drag.
The FPM projection onto $\nabla\phi_x$ applies the same flow quantities to the streamwise force.
The present formulation thus provides a means of examining the interplay between analogous force-producing mechanisms in the context of drag generation.
Second, the airfoil is stationary in a steady freestream.
Classical theory then predicts a constant bound circulation, no wake shedding, and a steady load once initial transients have decayed.
It therefore cannot account for the drag fluctuations in Fig.~\ref{fig:CaseA_CD}.
The disturbance is instead produced by the flow itself.
K-H vortices shed from the separated shear layer act on the airfoil through their induced velocity fields.
As they convect toward and past the trailing edge, they also accelerate the surrounding fluid.
The airfoil thus experiences an unsteady environment similar to that of a vortex--airfoil or gust--airfoil interaction, without any imposed motion.

These results indicate that competing vortex-induced and acceleration-induced mechanisms, familiar from classical lift theory, also govern instantaneous pressure drag in a viscous, separated flow with intrinsic unsteadiness.
A description of the unsteady loading based on the
vorticity-induced term alone would therefore underestimate
the pressure drag following vortex shedding, even though
this term dominates the mean loading.
The importance of acceleration-related forces in streamwise
force generation has also been demonstrated in compressible
flows over pitching airfoils, albeit in the context of
prescribed body motion~\citep{ma2024reynolds}.

\subsection{Interplay between Vorticity-Induced and Density-Gradient Force Contributions} \label{sec:Compressible}
The analysis is now extended to compressible flow regimes to examine the interplay between the density-gradient and vorticity-induced force contributions.
We first consider Case-B, in which the increase in freestream Mach number to $M_\infty=0.65$ introduces stronger compressibility effects while retaining the airfoil geometry and angle of attack of Case-A.
This configuration provides an opportunity to examine how the aerodynamic loading associated with the intrinsic instability of the separated shear layer is influenced by the accompanying shock and expansion-wave dynamics.

\subsubsection{Pressure-Drag Reconstruction and Temporal Evolution}

\begin{figure}[!h]
    \centering
    \includegraphics[width=\linewidth]
    {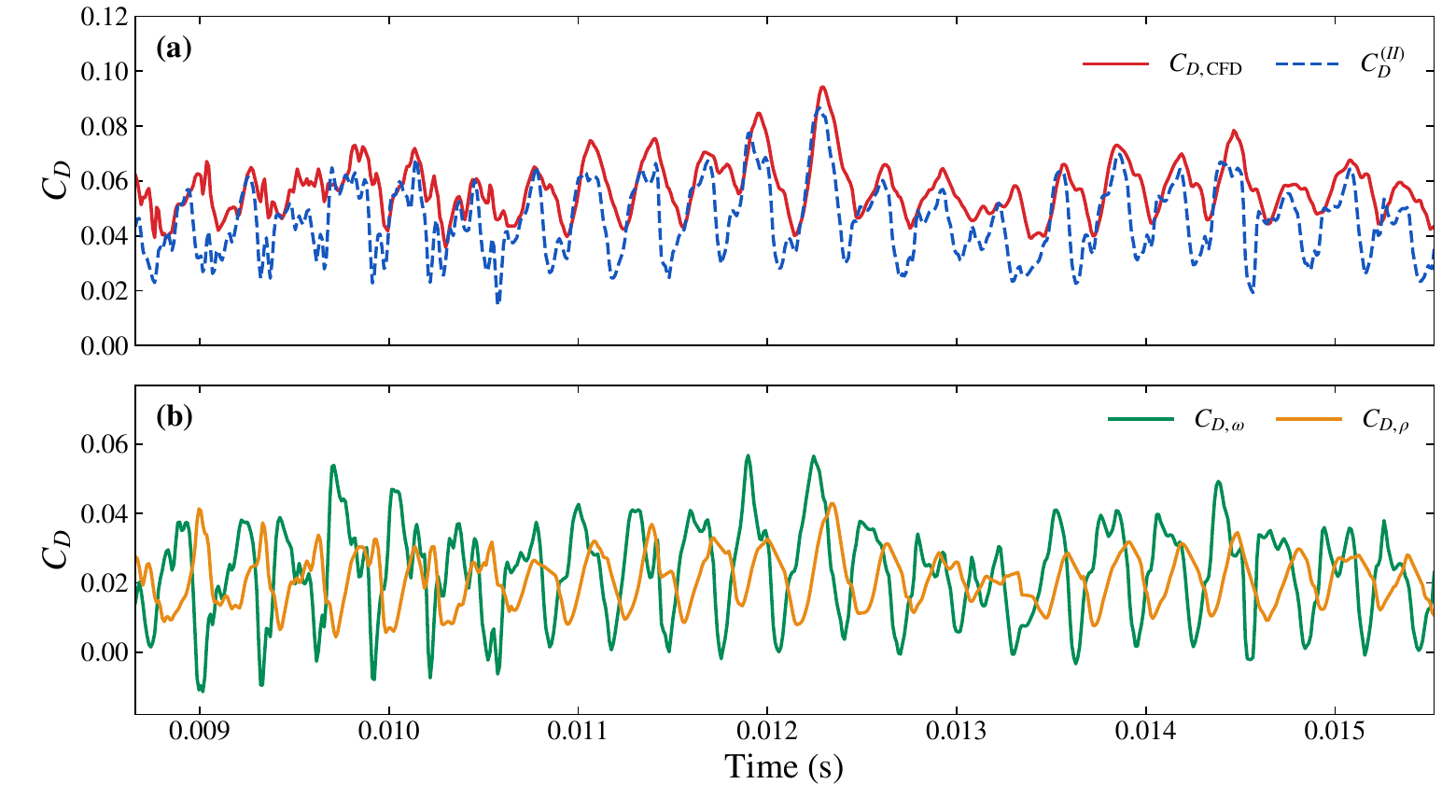}
    \caption{Case-B: Temporal evolution of (a) the pressure-drag
    coefficient obtained from CFD and Source Term~II,
    and (b) the individual vorticity-induced and
    density-gradient force contributions.}
    \label{fig:CaseB_CD}
\end{figure}

Figure~\ref{fig:CaseB_CD}a compares the pressure-drag coefficient obtained directly from the CFD solution with $C_D^{(II)}$, which comprises the vorticity-induced and density-gradient force contributions.
Reasonably good agreement is obtained despite the omission of the remaining force contributions.
The time-averaged value of $C_D^{(II)}$ accounts for approximately $80.4\%$ of the pressure drag obtained from CFD, as summarized in Table~\ref{tab:CaseB_drag}.
The inclusion of all four contributions increases the reconstructed value to $94.3\%$ of the
CFD pressure drag (not shown for brevity).
\begin{table}
    \centering
    \caption{Case-B: Time-averaged pressure-drag coefficients
    and selected FPM contributions.
    Percentages in parentheses are relative to
    $\overline{C_{D,\mathrm{CFD}}}$.}
    \label{tab:CaseB_drag}
    \setlength{\tabcolsep}{12pt}
    \begin{tabular}{cccc}
        \toprule
        $\overline{C_{D,\mathrm{CFD}}}$ &
        $\overline{C_D^{(II)}}$ &
        $\overline{C_{D,\omega}}$ &
        $\overline{C_{D,\rho}}$ \\
        \midrule
        0.0554 &
        0.0445 (80.4\%) &
        0.0226 (40.7\%) &
        0.0219 (39.6\%) \\
        \bottomrule
    \end{tabular}
\end{table}
As anticipated, the relative importance of the density-gradient contribution increases considerably
with increasing Mach number.
In contrast to Case-A, where the vorticity-induced contribution dominates the pressure drag, the
time-averaged density-gradient and vorticity-induced contributions in Case-B are nearly equal, accounting for approximately $49\%$ and $51\%$ of Source Term~II, respectively.

Of particular interest, however, is the temporal relationship between these two contributions.
Figure~\ref{fig:CaseB_CD}b reveals that increases in $C_{D,\omega}$ are frequently accompanied by reductions in $C_{D,\rho}$, and vice versa.
Cross-spectral analysis of the two force histories reveals a dominant frequency of approximately
$3.24\,\mathrm{kHz}$, at which the phase difference is approximately $-125^\circ$, with a magnitude-squared coherence of $0.99$.
Thus, although the two mechanisms contribute nearly equally to the mean pressure drag, their instantaneous contributions tend to counteract one another.

\subsubsection{Spatial Origins of Competing Force Contributions}

\begin{figure}[!h]
    \centering
    \includegraphics[width=\linewidth,trim={0 200 0 0},clip]
    {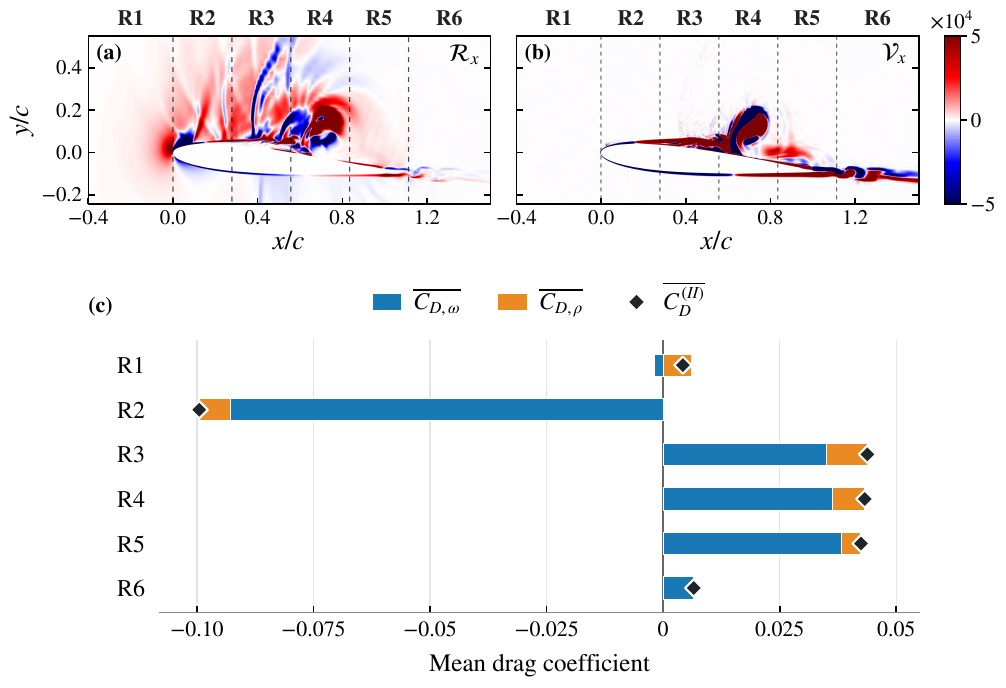}
   \caption{Case-B: Instantaneous force maps of (a) $\mathcal{R}_x$ and
(b) $\mathcal{V}_x$ showing the six integration regions.}
    \label{fig:CaseB_regions}
\end{figure}

To elucidate the spatial origins of this competing behavior, we examine the distributions of the density-gradient and vorticity-related force integrands, $\mathcal{R}_x$ and $\mathcal{V}_x$, respectively.
Representative instantaneous distributions are shown in Fig.~\ref{fig:CaseB_regions}.
The two integrands exhibit distinctly different spatial distributions.
While $\mathcal{V}_x$ is predominantly concentrated within the boundary layer, separated shear layer, and shed vortices, $\mathcal{R}_x$ additionally exhibits pronounced signatures associated with the shocks and expansion waves extending into the surrounding flow.
The spatial separation between these force signatures motivates an examination of the relationship between force contributions originating in different regions of the flow.

The flow field is partitioned into six streamwise regions, as indicated in Fig.~\ref{fig:CaseB_regions}.
These encompass the leading-edge interaction (R1), the accelerated flow over the forward portion of the suction surface (R2), the shock--shear-layer interaction (R3), shear-layer roll-up and vortex formation (R4), the trailing-edge region (R5), and the immediate wake (R6).
The two force integrands are independently integrated within each region to obtain the corresponding regional force coefficients, $C_{D,\omega}^{(m)}$ and $C_{D,\rho}^{(n)}$.
The sums of the regional contributions reproduce the full-domain force fluctuations observed in Fig.~\ref{fig:CaseB_CD}. 

The relationship between the regional force fluctuations is investigated using co-spectral analysis~\citep{katul2013co,jacobi2021interactions}.
Since $C_D^{(II)}=C_{D,\omega}+C_{D,\rho}$,
\begin{equation}
    P_{II}(f)
    =
    P_{\omega}(f)+P_{\rho}(f)
    +2\operatorname{Re}\left[G_{\omega\rho}(f)\right],
    \label{eq:STII_spectrum}
\end{equation}
where $P_{\omega}$ and $P_{\rho}$ denote the individual power spectral densities and $G_{\omega\rho}$ denotes their cross-spectral density.
The co-spectrum, $\operatorname{Re}[G_{\omega\rho}]$, therefore quantifies the reinforcement or attenuation of the combined force fluctuations.
At the dominant frequency, the spectral power of $C_D^{(II)}$ is approximately $47\%$ of the sum of the individual spectral powers, indicating substantial attenuation arising from the opposing behavior of the two force contributions.

To identify the spatial origins of this attenuation, the cross-spectral density between each pair of
regional force contributions is evaluated as
\begin{equation}
    G_{mn}(f)
    =
    \left\langle
    \widehat{C}_{D,\omega}^{(m)*}(f)
    \widehat{C}_{D,\rho}^{(n)}(f)
    \right\rangle,
    \label{eq:regional_cross_spectrum}
\end{equation}
where the hat denotes the Fourier transform of the fluctuating component, the asterisk denotes complex conjugation, and the angular brackets denote averaging over temporal blocks.
The cross-spectral densities are estimated using Welch's method, with Hann windows
comprising 512 samples and a $50\%$ overlap.
The phase difference is defined as $\arg[G_{mn}(f)]$, with negative values indicating that the density-gradient force fluctuations lag the vorticity-induced force fluctuations.

The cross-spectrum between the sums of the regional force contributions is recovered by summing over
all regional pairs: 
\begin{equation}
    \widetilde{G}_{\omega\rho}(f)
    =
    \sum_{m=1}^{6}\sum_{n=1}^{6}G_{mn}(f).
    \label{eq:regional_cross_spectrum_sum}
\end{equation}
To quantify the relative importance of these individual contributions, the regional co-spectrum is normalized as
\begin{equation}
    \mathcal{S}_{mn}(f)
    =
    100
    \frac{\operatorname{Re}[G_{mn}(f)]}
    {\displaystyle
    \sum_{i=1}^{6}\sum_{j=1}^{6}|G_{ij}(f)|}.
    \label{eq:normalized_cospectrum}
\end{equation}
Positive and negative values of $\mathcal{S}_{mn}$ identify regional pairs that reinforce and counteract the combined force fluctuations, respectively.

\begin{figure}[!h]
    \centering
    \includegraphics[width=0.65\linewidth]
    {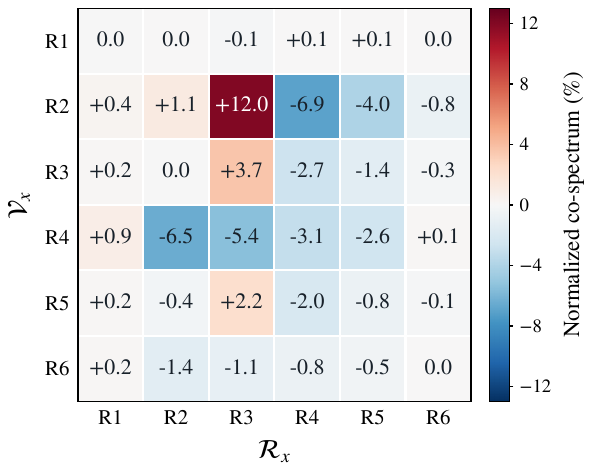}
    \caption{Case-B: Normalized co-spectrum between regional
    vorticity-induced and density-gradient force
    contributions at the dominant frequency of
    approximately $3.24\,\mathrm{kHz}$.}
    \label{fig:CaseB_cospectrum}
\end{figure}

Figure~\ref{fig:CaseB_cospectrum} shows the normalized co-spectrum at $3.24\,\mathrm{kHz}$.
Interestingly, despite the opposing behavior of the global force contributions, the regional contributions exhibit both reinforcing and competing relationships.
The strongest reinforcing contribution occurs between $\mathcal{V}_x$ in R2 and $\mathcal{R}_x$ in R3, with a normalized co-spectrum of $+12.0\%$ and a phase difference of approximately $-31^\circ$.
The competing relationships, on the other hand, predominantly involve R4. 
Specifically, $\mathcal{R}_x$ in R4 opposes $\mathcal{V}_x$ in R2 ($-6.9\%$), with a phase difference of approximately $-166^\circ$.
Furthermore, $\mathcal{V}_x$ in R4 opposes $\mathcal{R}_x$ across R2--R5, most prominently in R2 ($-6.5\%$) and R3 ($-5.4\%$).

Of particular significance is the predominance of off-diagonal contributions.
While the sum of the diagonal elements is slightly positive ($+0.9\%$), the sum of the off-diagonal elements is $-20.6\%$.
The attenuation of the combined force fluctuations at this frequency therefore arises predominantly from competing contributions originating in spatially distinct regions of the flow, rather than from local cancellation between the two mechanisms.

\subsubsection{Physical Interpretation of Wave--Vortex Interactions}
\begin{figure}[!h]
    \centering
    \includegraphics[width=\linewidth]{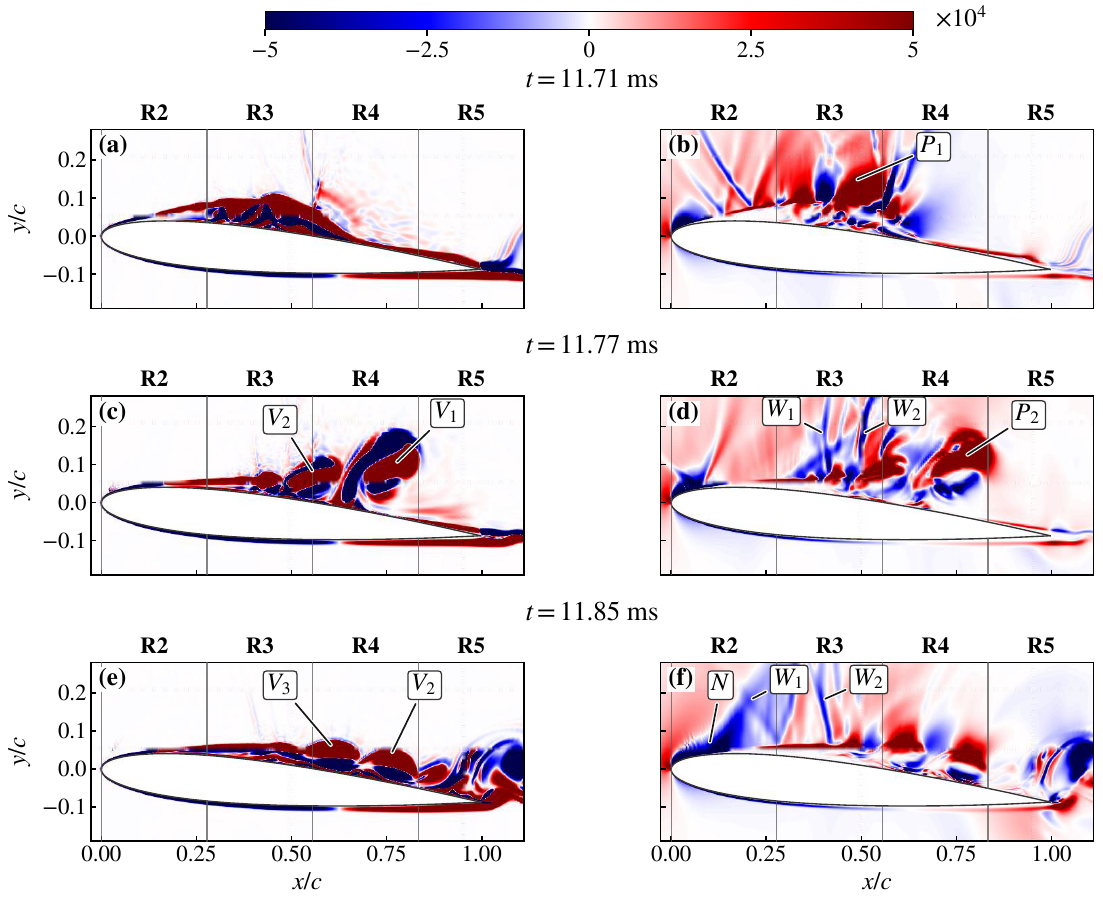}
    \caption{Case-B: Temporal evolution of $\mathcal{V}_x$ (a,c,e) and $\mathcal{R}_x$ (b,d,f) during a representative vortex-shedding cycle.}
    \label{fig:CaseB_sequence}
\end{figure}

To elucidate the physical mechanisms underlying the reinforcing and competing force contributions identified through the co-spectral analysis, Fig.~\ref{fig:CaseB_sequence} shows the temporal evolution of $\mathcal{V}_x$ and $\mathcal{R}_x$ during a representative vortex-shedding cycle.

As in Case-A, the separated shear layer undergoes cyclic roll-up and vortex shedding through KH instability. 
At the higher Mach number considered here, however, these dynamics are accompanied
by the generation and propagation of compression and expansion waves.
The amplification of KH disturbances causes the shear layer to undergo large transverse displacements prior to vortex roll-up.
At $t=11.71\,\mathrm{ms}$, the shear layer is displaced away from the airfoil surface (Fig.~\ref{fig:CaseB_sequence}a), accelerating the flow over it and producing a region of reduced pressure and density.
The associated density gradients manifest as an extensive drag-producing region, $P_1$, in R3 (Fig.~\ref{fig:CaseB_sequence}b); this corresponds to the strong positive re-inforcement R2--R3 discussed above.

As the instability develops further, the shear layer rolls up into vortices $V_1$ and $V_2$, which convect into R4 at $t=11.77\,\mathrm{ms}$ (Fig.~\ref{fig:CaseB_sequence}c).
As in Case-A, these vortices exhibit pronounced positive $\mathcal{V}_x$ signatures and thus contribute to an increase in pressure drag.
Unlike Case-A, however, the roll-up of the shear layer is accompanied by the generation of upstream-propagating compression waves, denoted by $W_1$ and $W_2$ in Fig.~\ref{fig:CaseB_sequence}d.
These waves produce negative $\mathcal{R}_x$ signatures in R3 that counteract the vortex-induced drag in R4, illustrating the physical mechanism underlying the negative co-spectrum for the R4--R3 combination.

By $t=11.85\,\mathrm{ms}$, $V_1$ has convected toward the trailing edge, while $V_2$ and the newly formed vortex $V_3$ occupy R4 (Fig.~\ref{fig:CaseB_sequence}e).
Meanwhile, $W_1$ propagates upstream into R2, where its  negative $\mathcal{R}_x$ signature merges with that associated with the development of a local supersonic pocket near the  leading edge, forming the extended region $N$ (Fig.~\ref{fig:CaseB_sequence}f).
Periodic formation and collapse of such supersonic pockets under steady freestream conditions have previously been documented in transonic airfoil flows~\citep{moise2024connecting}.
The density-gradient forces in R2 and R3 counteract the increased vortex-induced drag in R4, providing a physical interpretation of the negative co-spectra for R4--R2 and R4--R3.

An important consequence of shear-layer instability in compressible flows is thus revealed through FPM.
While the downstream convection of vortices generates drag, the accompanying upstream-propagating wave disturbances and the modulation of locally supersonic flow give rise to
density-gradient forces that partially compensate for this drag.
The moderation of the instantaneous pressure-drag fluctuations is therefore attributable, in part, to interactions between vortical and compressibility-related mechanisms originating in spatially distinct regions of the flow.

To examine whether this competing relationship is a more general feature of separated compressible flows, the analysis is subsequently extended to the SRP configuration (Case-C), which exhibits strong shock--shear-layer interactions in a fundamentally different flow geometry.

\subsubsection{Persistence of the Competing Mechanism at Supersonic Mach Numbers}
\label{sec:SRP_results}

\begin{figure}[!h]
    \centering
    \includegraphics[width=\linewidth]
    {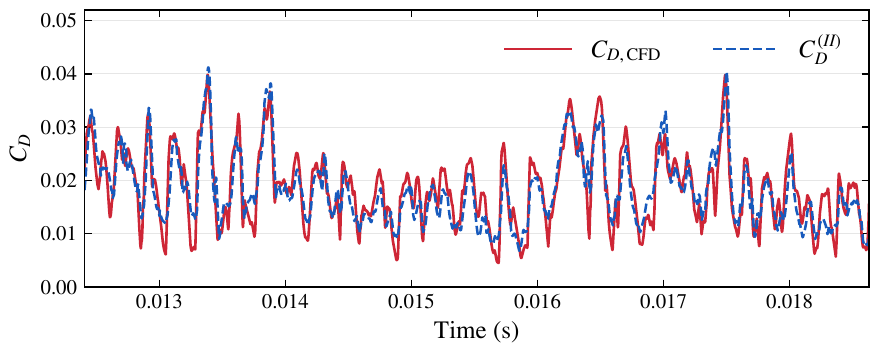}
    \caption{Case-C: Comparison of $C_{D,\mathrm{CFD}}$ and
    $C_D^{(II)}$.}
    \label{fig:SRP_CD}
\end{figure}

Having identified the competing behavior between $C_{D,\rho}$
and $C_{D,\omega}$ in Case-B, we now examine whether a similar relationship exists in Case-C. 
Figure~\ref{fig:SRP_CD} compares the pressure-drag coefficient obtained directly from the CFD solution with that reconstructed
using $C_D^{(II)}$.
Excellent agreement is obtained in both the mean and temporal evolution of the pressure drag, with $\overline{C_D^{(II)}}$ accounting for approximately $98.4\%$ of $\overline{C_{D,\mathrm{CFD}}}$.
The contributions from other source terms are negligible in comparison.

\begin{table}
    \centering
    \caption{Case-C: Time-averaged pressure-drag coefficients and
    individual contributions.}
    \label{tab:SRP_drag}
    \begin{tabular}{ccccc}
        \toprule
        $\overline{C_{D,\mathrm{CFD}}}$ &
        $\overline{C_D^{(II)}}$ &
        $\overline{C_{D,\omega}}$ &
        $\overline{C_{D,\rho}}$ &
        \textbf{Error (\%)} \\
        \midrule
        0.0184 & 0.0181 & $-0.0337$ & 0.0518 & 1.63 \\
        \bottomrule
    \end{tabular}
\end{table}

\begin{figure}[!h]
    \centering
    \includegraphics[width=\linewidth]
    {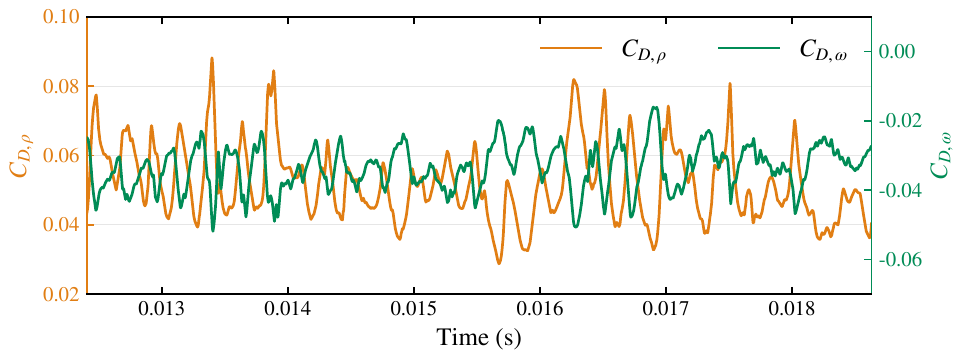}
    \caption{Case-C: Temporal evolution of $C_{D,\rho}$ and
    $C_{D,\omega}$.}
    \label{fig:SRP_components}
\end{figure}

As in Case-B, the temporal evolution of $C_{D,\rho}$ and $C_{D,\omega}$ in Case-C reveals a predominantly competing relationship between the two force contributions (Fig.~\ref{fig:SRP_components}).
A common dominant frequency of approximately $3.91\,\mathrm{kHz}$ is identified, at which the magnitude-squared coherence is $0.974$ and the phase difference is approximately $-151^\circ$.
The two contributions are therefore closer to an anti-phase relationship than in Case-B.
The competing behavior identified in the airfoil configuration thus persists in a geometrically and dynamically distinct shock-dominated flow.

An important distinction from Case-B, however, emerges upon examining the time-averaged force contributions summarized in Table~\ref{tab:SRP_drag}.
While both $\overline{C_{D,\rho}}$ and $\overline{C_{D,\omega}}$ are positive in the airfoil configurations, they have opposite signs in Case-C.
The negative $\overline{C_{D,\omega}}$ offsets approximately $65\%$ of the positive $\overline{C_{D,\rho}}$.
The competition between the two force-producing mechanisms therefore extends beyond their instantaneous fluctuations and also governs the mean pressure drag.
A negative vortical force contribution was also identified by \citet{liu2014longitudinal} using a different force-decomposition formulation, wherein the purely rotational component of the
Lamb-vector force becomes thrust-producing in compressible flow over a circular cylinder.

\begin{figure}[!h]
    \centering
    \includegraphics[width=\linewidth]
    {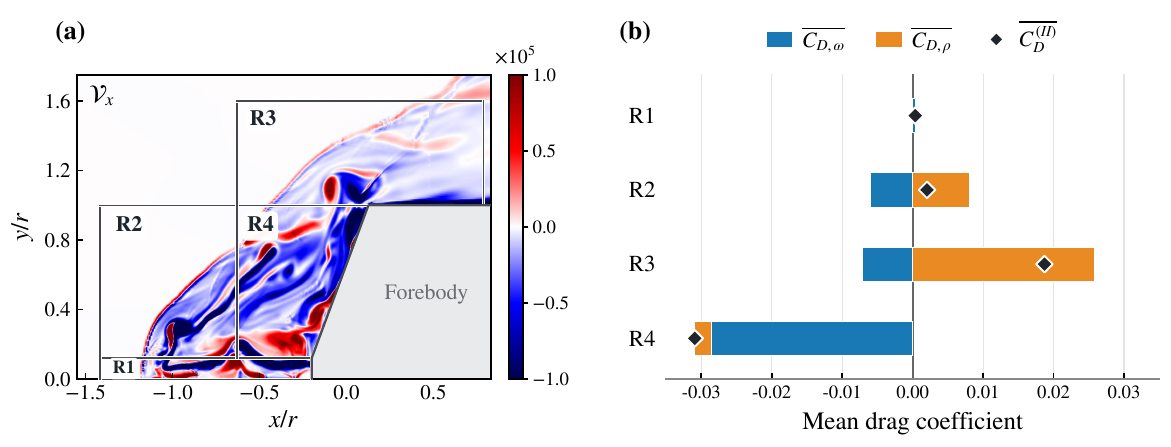}
      \caption{(a) Spatial partitioning of the flow domain and
    (b) time-averaged pressure-drag contributions from the
    four regions in Case-C.}
    \label{fig:SRP_regions}
\end{figure}

To identify the spatial origin of this behavior, the flow region upstream of and adjacent to the forebody is divided into four subregions, as illustrated in Fig.~\ref{fig:SRP_regions}a.
These regions are selected to distinguish the jet column
and its associated shear layer (R1), the interaction of the
counterflowing jet with the freestream (R2), the deflected
flow and shock system near the shoulder (R3), and the
recirculation region (R4).
The regional force contributions (Fig.~\ref{fig:SRP_regions}b) reveal that the recirculation region (R4) accounts for most of the negative vorticity-induced drag, whereas R2 and R3 account for most of the positive density-gradient contribution. 
The net contribution from R1 is negligible by comparison.

\begin{figure}[!h]
    \centering
    \includegraphics[width=0.6\linewidth]
    {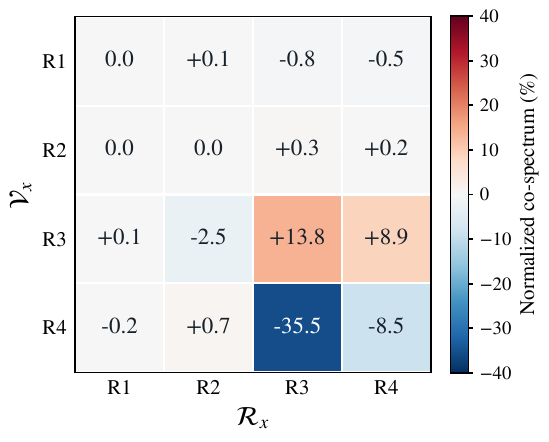}
    \caption{Normalized co-spectrum between the regional
    contributions of $\mathcal{V}_x$ and $\mathcal{R}_x$
    at the dominant frequency for Case-C.}
    \label{fig:SRP_cospectrum}
\end{figure}

The normalized co-spectrum at the dominant frequency (Fig.~\ref{fig:SRP_cospectrum}) reveals that the strongest opposition occurs between $\mathcal{V}_x$ in R4 and $\mathcal{R}_x$ in R3 ($-35.5\%$), with a phase difference of approximately $171^\circ$.
This nearly anti-phase relationship suggests that the competing force fluctuations arise primarily from the coupling between the vortical dynamics of the recirculation region and the unsteady shock system near the shoulder.
\begin{figure}[!h]
    \centering
    \includegraphics[width=\linewidth]
    {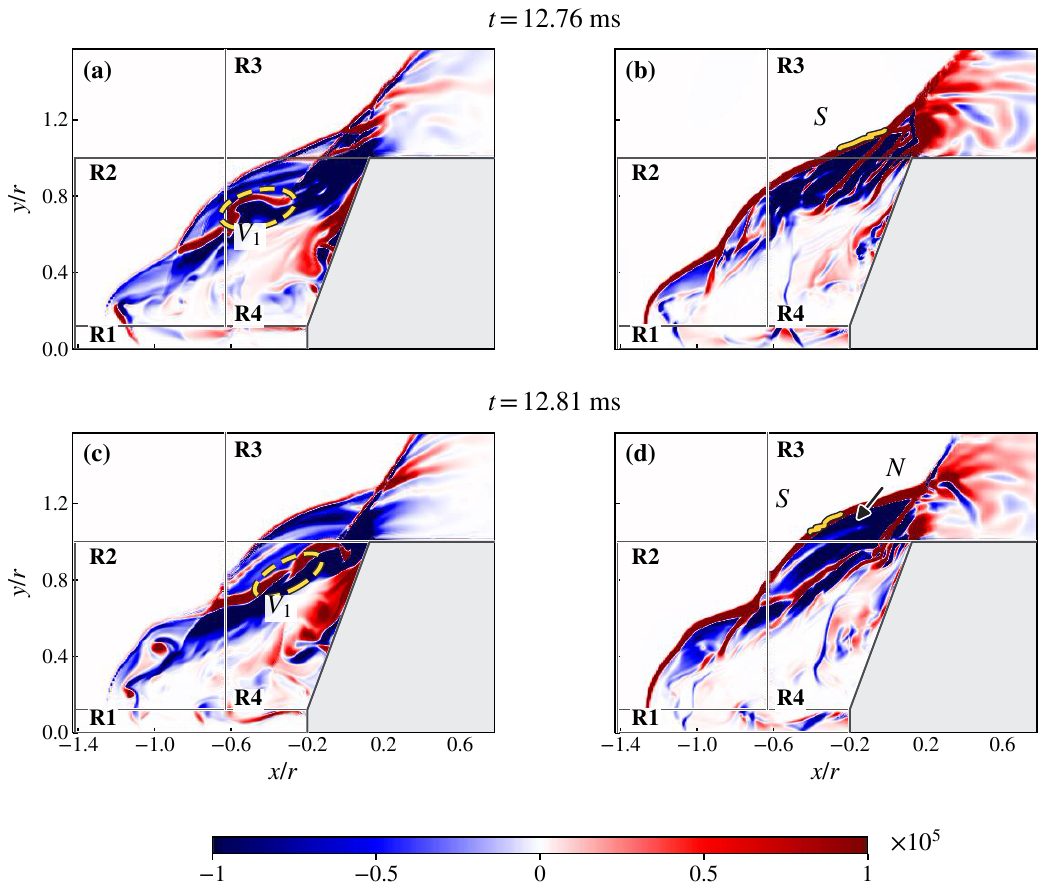}
    \caption{Case-C: Evolution of the vorticity-induced (left) and
    density-gradient (right) force maps illustrating the
    interplay between vortex convection and shock displacement.}
    \label{fig:SRP_sequence}
\end{figure}

To elucidate the flow dynamics underlying this negative co-spectral contribution, we examine the sequence of force maps in Fig.~\ref{fig:SRP_sequence}.
The vortical structure denoted by $V_1$ enters R4 and convects along the shear layer enclosing the recirculation region (Figs.~\ref{fig:SRP_sequence}a,c).
Its positive force signature renders the net vorticity-induced drag within R4 less negative.
Simultaneously, the bow shock, denoted by $S$, is displaced away from the forebody (Figs.~\ref{fig:SRP_sequence}b,d).
This displacement is accompanied by the emergence of an extended region of negative $\mathcal{R}_x$, denoted by $N$, within R3.
The negative force signature represents a drag-reducing contribution associated with the displacement of the shock.
The increase in the vorticity-induced drag in R4 is thus accompanied by a drag-reducing density-gradient force signature in R3, illustrating the physical origin of the negative co-spectrum between these two regions.

Although the nature of the wave--vortex interactions differs between Cases-B and C, a common physical feature is the coupling between the dynamics of shear layers bounding regions of recirculating flow and the surrounding shock system.
The associated aerodynamic force contributions can oppose one another despite originating in spatially distinct regions of the flow.
Consequently, the fluctuations in the net pressure drag conceal considerably larger fluctuations associated with the individual force-producing mechanisms.
These observations suggest that such spatially distributed competition may be a more general feature of unsteady compressible separated flows, a possibility that warrants investigation across a broader range of configurations.

These findings have implications for both reduced-order
modeling and flow control.
Reduced-order models of unsteady compressible loading must adequately represent the coupling between vortical and wave-related mechanisms to capture their competing effects on the instantaneous aerodynamic loading.
Similarly, flow-control strategies targeting shear-layer instabilities may modify both the vortical and wave-related force contributions, with the resulting aerodynamic response depending on changes in their relative magnitudes and phases.

\section{Conclusions}
\label{sec:Conclusions}

The present investigation demonstrates that the instantaneous pressure drag in compressible separated flows is governed not only by the individual contributions associated with vorticity, local fluid acceleration, and density gradients, but also by their temporal interplay.
The relative importance of a force-producing mechanism in an unsteady flow therefore cannot be inferred solely from its contribution to the mean aerodynamic loading.

For the low-subsonic airfoil, the vorticity-induced contribution accounts for approximately $80\%$ of the event-averaged reconstructed pressure drag.
However, the temporal evolution of the drag during extreme events cannot be explained by the vorticity-induced contribution alone.
The departure of vortices from the trailing-edge region is accompanied by a pronounced reduction in the vorticity-induced drag, which is partially compensated by the local-acceleration contribution arising from temporal variations in the velocity field induced by the vortices.
Although its event-averaged contribution is relatively small, local fluid acceleration substantially moderates the instantaneous drag fluctuations.
This behavior draws an interesting parallel with the interplay between circulatory and non-circulatory forces in classical unsteady aerodynamics, but in the context of drag generation over a stationary airfoil where the unsteadiness is intrinsic to the flow.

An additional competing mechanism emerges when the dynamics of the separated shear layer are accompanied by significant compressibility effects.
For the Mach~0.65 airfoil, the density-gradient and vorticity-induced contributions are comparable in their time-averaged magnitudes, but their fluctuations predominantly oppose one another.
At the dominant frequency, this competition reduces the spectral power of their combined contribution by approximately $53\%$ relative to the sum of their individual spectral powers.
The regional co-spectral analysis reveals that this attenuation arises primarily from contributions originating in spatially distinct regions of the flow.
The force maps relate this behavior to the downstream convection of vortices and the upstream propagation of wave disturbances accompanying the roll-up of the separated shear layer.

A similar competing relationship is observed in the SRP configuration, despite the substantial differences in geometry, Mach number, and flow topology.
Here, the evolution of vortical structures within the recirculation region is coupled to the displacement of the bow shock, giving rise to opposing force fluctuations.
The competition in this configuration also extends to the mean loading, with the negative vorticity-induced contribution offsetting approximately $65\%$ of the positive density-gradient contribution.

A common physical feature of these two configurations is the coupling between vortical structures evolving within the shear layers bounding regions of recirculating flow and the generation, propagation, and displacement of compression and expansion waves.
The associated aerodynamic force contributions can oppose one another despite originating in spatially distinct regions of the flow.
Consequently, the fluctuations in the net pressure drag conceal considerably larger fluctuations associated with the individual force-producing mechanisms.
These observations suggest that such spatially distributed competition may be a more general feature of unsteady compressible separated flows, a possibility that warrants investigation across a broader range of configurations.

From a methodological standpoint, the implementation of FPM within a general-purpose commercial flow solver, exploiting the mathematical equivalence between the auxiliary-potential equation and steady heat conduction, facilitates its application without requiring a dedicated potential solver.
The formulation and its numerical implementation remain applicable in the incompressible limit.
Combined with spatial partitioning and co-spectral analysis, FPM provides a means of examining not only where aerodynamic forces originate, but also how distinct flow mechanisms interact to determine the net loading.

\section*{Acknowledgments}
This work was supported in part by the Office of Naval Research (ONR) under Grant No.~N00014-26-1-2288, with Dr.~Leighton Myers serving as the Program Officer. 
The views and conclusions expressed herein are those of the authors and do not necessarily reflect the official policies or positions of ONR or the U.S. Government. 
The authors also acknowledge the computational resources provided by the High Performance Computing Center at Oklahoma State University, which is supported in part by the National Science Foundation under Grant No.~OAC-1531128.

\bibliography{Reference}
\end{document}